\documentclass[prl,reprint,aps,superscriptaddress,longbibliography]{revtex4-2}
\usepackage{graphicx}
\usepackage{dcolumn}
\usepackage{bm}
\usepackage{braket}
\usepackage{amsmath}
\usepackage{amssymb}
\usepackage{feynmp}
\usepackage{graphics}
\usepackage{enumerate}
\usepackage{CJKutf8}
\usepackage[dvipsnames]{xcolor}

\usepackage[normalem]{ulem} 
\usepackage[hidelinks]{hyperref}

\everymath{\displaystyle}

\newcommand{\nn}{\nonumber}
\def\i{\mathrm{i}}
\def\e{\mathrm{e}}

\begin{document} 

\title{$\mathbb{Z}_2$ Wigner crystal}

\author{Naoto Nakatsuji}
\affiliation{Department of Physics and Astronomy, Stony Brook University, Stony Brook, New York 11794, USA}

\author{M. Nabil Y. Lhachemi}
\affiliation{Department of Physics and Astronomy, Stony Brook University, Stony Brook, New York 11794, USA}

\author{Lei Chen}
\affiliation{Department of Physics and Astronomy, Stony Brook University, Stony Brook, New York 11794, USA}

\author{Valentin Cr\'epel}
\affiliation{Department of Physics, University of Toronto, 60 St. George Street, Toronto, ON, M5S 1A7 Canada}

\author{Jennifer Cano}
\affiliation{Department of Physics and Astronomy, Stony Brook University, Stony Brook, New York 11794, USA}
\affiliation{Center for Computational Quantum Physics, Flatiron Institute, New York, New York 10010, USA}

\date{\today}

\begin{abstract}
Wigner crystallization, characterized by spontaneous breaking of translational symmetry due to electron–electron interactions, can give rise to a rich variety of unconventional crystalline phases. However, interaction-induced crystallization is typically accompanied by magnetic order, which breaks time-reversal symmetry and invalidates the $\mathbb{Z}_2$ topological classification. Here, we show that Wigner crystallization can preserve time-reversal symmetry, giving rise to a  topological crystalline phase with a nontrivial $\mathbb{Z}_2$ invariant.
Using a spinful generalization of the 
$\lambda$-jellium model, we show how tuning the parent-band quantum geometry drives transitions between topologically distinct crystalline phases.
We then demonstrate that suppressing the short-range component of the interaction via Holstein electron–phonon coupling stabilizes a topological crystal in which both spin species crystallize on the same spatial lattice, leaving no local magnetic moments.
We characterize its competition with the ferromagnetic and antiferromagnetic crystalline phases and identify the screening conditions governing its stability. Finally, we discuss possible material realizations in two-dimensional materials and thin films. 
\end{abstract}

\maketitle

{\em Introduction---}
\begin{figure}[t]
    \centering
    \includegraphics[width=0.45\textwidth]{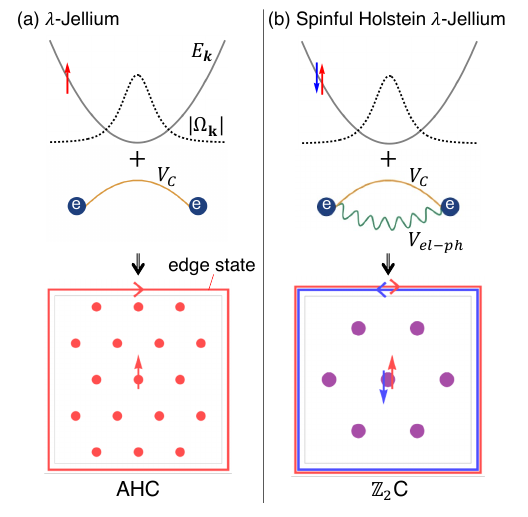}
    \caption{Comparison of models with topological Hartree–Fock ground states. 
    At sufficient Berry curvature concentration, (a) the $\lambda$-jellium model~\cite{soejima2025lambda} exhibits an anomalous Hall crystal (AHC), while (b) the spinful Holstein $\lambda$-jellium model exhibits a $\mathbb{Z}_2$ crystal ($\mathbb{Z}_2$C). Colored arrows along boundaries indicate the propagation directions of topological edge states.
    }
    \label{fig:summaryfigure}
\end{figure}
Recent studies have uncovered a rich landscape of Wigner crystallized phases in two-dimensional materials, where nontrivial quantum geometry~\cite{dong2024anomalous,soejima2024anomalous,tan2024parent,crepel2025efficient,joy2023wigner,joy2025chiral,zeng2024sublattice,valenti2025quantum,morales2026non,desrochers2026electronic,desrochers2026superconductivity,hirsbrunner2026topological,froese2026influence,bernevig2026berry} and nonmonotonic band dispersions~\cite{han2026evidence,nguyen2026coexisting,zhou2026competing,kalantre2026fermiology,dong2026crystals,abouelkomsan2026rhombohedral,deng2026metallic,guerci2026quantum} intertwine with strong interactions to stabilize novel crystalline states. These phases extend the traditional study of Wigner crystallization beyond the two-dimensional electron gas (2DEG)~\cite{PhysRev.46.1002,PhysRevLett.42.795,PhysRevLett.60.2765,tanatar1989ground,attaccalite2002correlation,drummond2009phase,PhysRevB.84.115115,smith2024unified,azadi2024quantum}.
A striking example of an unconventional crystalline phase is the anomalous Hall crystal (AHC), a topological phase in which spontaneous electronic crystallization is accompanied by time-reversal symmetry breaking and a quantized Hall response~\cite{dong2024anomalous}. This raises a natural question: can an electronic crystal realize a topological phase while preserving time-reversal symmetry, thereby hosting a nontrivial $\mathbb{Z}_2$ invariant~\cite{kane2005Z2}?

We refer to a crystalline phase characterized by a nontrivial $\mathbb{Z}_2$ invariant as a $\mathbb{Z}_2$ crystal ($\mathbb{Z}_2$C), shown schematically in Fig.~\ref{fig:summaryfigure}. A key challenge in realizing this phase is that electronic crystallization requires strong interactions, which favor spin polarization or magnetic order to reduce the cost of short-range Coulomb repulsion~\cite{tanatar1989ground,attaccalite2002correlation,drummond2009phase,smith2024unified,azadi2024quantum,chen_qgd,hu_fm,PhysRevB.84.115115}.  
Since magnetic order breaks time-reversal symmetry, it is incompatible with the $\mathbb{Z}_2$ invariant~\cite{kane2005Z2}. 
Importantly, avoiding spin polarization alone is not sufficient: even with vanishing net magnetization, the two spin species may crystallize on distinct, spatially offset sublattices, forming an antiferromagnetic crystal whose local moments spontaneously break time-reversal symmetry. 
Realizing a $\mathbb{Z}_2$C requires both spin species to crystallize on a common lattice.

Here, we demonstrate the coexistence of electronic crystallization, time-reversal symmetry, and nontrivial topology. We show that suppressing the short-range component of the interaction potential enables both spin species to spontaneously crystallize on the same spatial lattice, realizing a Wigner crystal that preserves time-reversal symmetry and can support a nontrivial $\mathbb{Z}_2$ invariant. 
The suppression of magnetic ordering by reducing short-range repulsion is reminiscent of the competition between spin- and charge-density-wave ordering in extended Hubbard models~\cite{PhysRevB.39.9397,PhysRevB.48.7140}.

We demonstrate this mechanism by introducing the spinful Holstein $\lambda$-jellium model, a generalization of the $\lambda$-jellium model~\cite{soejima2025lambda} with two additional ingredients: the spin degree of freedom, required for a time-reversal symmetric topological insulator state, and an electron-phonon coupling that tunes the short-range part of the interaction. This model, shown schematically in Fig.~\ref{fig:summaryfigure}, allows us to investigate the rich interplay between magnetic order and electron crystallization. 
We further compare the conventional parabolic dispersion with a quartic dispersion, which may favor spin-unpolarized crystallization at low densities, potentially expanding the regime in which a time-reversal-symmetric topological crystal can emerge.
Our results establish the $\mathbb{Z}_2$C
as a new class of topological Wigner crystal, extending the landscape of crystalline phases beyond conventional magnetically ordered states.
Furthermore, our analysis disentangles the three ingredients of the $\mathbb{Z}_2$C -- a spin-unpolarized crystal, time-reversal symmetry, and nontrivial topology -- and associates each with a simple criterion: the spin-flip gap of the ferromagnet, the sign of the effective interaction at the smallest reciprocal lattice vector of the crystal, and the Berry curvature enclosed in the crystalline Brillouin zone.

{\em Spinful $\lambda$-jellium model---} We first extend the $\lambda$-jellium model~\cite{soejima2025lambda} to include spin.
The single-particle Hamiltonian for one spin sector is given by
\begin{align}
    h^\uparrow_{0}(\bm{k}) = \Delta \left(
        \begin{array} {cc}
            \lambda^2|\bm{k}|^2 & -\lambda k_{-} \\
            -\lambda k_{+} & 1
	\end{array}
        \right) + \frac{|\bm{k}|^{2}}{r_{s}^2},
    \label{eq:H0}
\end{align}
while the Hamiltonian for the opposite spin is obtained via time-reversal, $h_0^\downarrow(\bm{k}) = \left[ h_{0}^{\uparrow}(-\bm{k})\right]^*$. 
The first term in Eq.~\eqref{eq:H0} exhibits an exactly flat lower band, separated by a gap $\Delta$ from a dispersive upper band. The quantum geometry of each band is controlled by $\lambda$. 
In addition to these kinetic terms, the Hamiltonian includes a Coulomb interaction term, $\frac{1}{r_s} H_{el-el}$, with momentum-space potential $V(\bm{q})=2\pi/|\bm{q}|$.
The full Hamiltonian is given explicitly in the \textit{End Matter}.
In our numerical calculations, we fix the electron density to $\rho=1/(\pi a^2)$, fix the Wigner-Seitz radius to $a=1$, and treat $r_s$ as an independent parameter controlling the strength of Coulomb interactions relative to the kinetic energy.

In what follows, we take $\Delta$ to infinity and study crystalline instabilities of the lower band. The resulting phase diagram at fixed electron density captures the interplay between Coulomb interaction strength, tuned by $r_s$, and the quantum geometry of the parent band, tuned by $\lambda$, which together shape the magnetic order and topology of the crystals. 
We obtain the phase diagram via self-consistent Hartree-Fock (HF) calculations. To focus on the competition between spin-polarized and spin-unpolarized states, we initially restrict our HF calculations to spin-conserving solutions. Although relaxing this constraint can modify the magnetic order and topology of some crystalline phases, we will show that the $\mathbb{Z}_2$C phase remains stable in a fully unrestricted HF calculation.

\begin{figure}[t]
    \centering
    \includegraphics[width=0.45\textwidth]{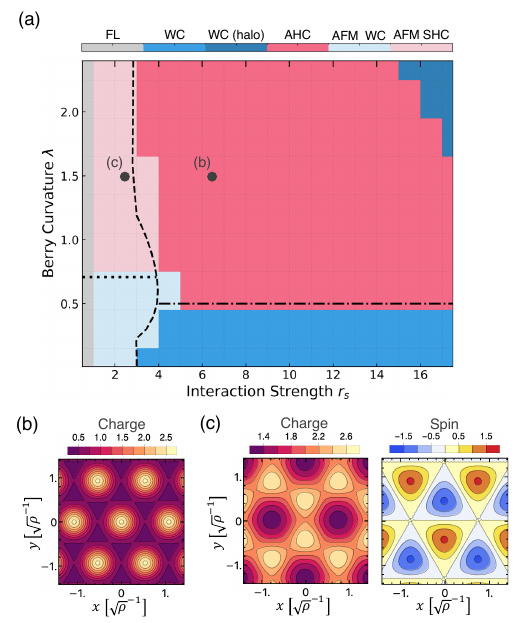}
    \caption{(a) Phase diagram of the spinful $\lambda$-jellium model obtained from spin-conserving HF calculations as a function of $\lambda$, which controls the concentration of Berry curvature, and $r_s$, which characterizes the ratio of Coulomb to kinetic energy. The phase diagram features a paramagnetic Fermi liquid (FL), Wigner crystal (WC), anomalous Hall crystal (AHC), antiferromagnetic Wigner crystal (AFM WC), and spin Hall crystal (SHC). The black dashed line indicates the ferromagnetic-to-antiferromagnetic transition predicted by the spin-flip criterion. The horizontal dash-dotted and dotted lines indicate the topological WC-to-AHC and AFM WC-to-SHC transitions, respectively, predicted by the Berry curvature criterion. (b) Real-space charge density of the AHC at the point indicated in (a). (c) Real-space charge density $n(\bm{r})$, and spin density $s_z(\bm{r})$ (defined in main text), of the AFM SHC at the point indicated in (a).}
    \label{fig:phasediagram}
\end{figure}

{\em Spin-polarized and -unpolarized Wigner crystals---} At fixed electron density, we compare two crystalline states: a spin-polarized state with one electron per emergent unit cell ($\nu = 1$), and an unpolarized state with two electrons per unit cell ($\nu = 2$). Assuming a triangular Bravais lattice, the corresponding lattice constant is
$L = \sqrt{2\pi\nu/\sqrt{3}}$.
We first consider an unscreened Coulomb interaction projected into the lower band of Eq.~\eqref{eq:H0}. 
Fig.~\ref{fig:phasediagram} shows the phase diagram obtained from self-consistent HF calculations assuming spin conservation (details in Supplementary Material (SM)~\ref{sec:HF}).
At $\lambda=0$, we see a transition from a paramagnetic Fermi liquid (FL) to an antiferromagnetic Wigner crystal (AFM WC) and then to a ferromagnetic Wigner crystal (WC) with increasing $r_s$.
This behavior is qualitatively consistent with quantum Monte Carlo calculations for the 2DEG~\cite{tanatar1989ground,attaccalite2002correlation,drummond2009phase,smith2024unified,azadi2024quantum}, although the phase transitions are shifted toward significantly lower $r_s$ values, as expected for a HF treatment.
The ferromagnetic-to-antiferromagnetic transition is well approximated by the point at which the spin-flip excitation energy of the homogeneous ferromagnetic reference state becomes negative, indicated by the black dashed line in Fig.~\ref{fig:phasediagram}(a), computed from the Bethe–Salpeter equation (see SM~\ref{sec:BS} for derivation).

{\em Anomalous and quantum spin Hall crystals---}
Concentrating the Berry curvature concentration by increasing $\lambda$ drives a topological phase transition.
For large $r_s$ where the system is fully spin-polarized, increasing $\lambda$ drives a transition to the AHC, a crystalline insulator with non-vanishing Chern number, consistent with Ref.~\cite{soejima2025lambda}.
The onset of the AHC is dictated by the quantum geometry of the underlying band: 
the topological phase transition occurs when a critical amount of Berry curvature is enclosed in the crystalline Brillouin zone (BZ)~\cite{soejima2024anomalous,dong2024stability,crepel2025efficient,soejima2025lambda}. 
In the spin-polarized state, this criterion predicts a transition at $\lambda^{C,\nu=1}=1/2$ (derivation in SM~\ref{app_sec_criterion}), which is indicated by the dot-dash line in Fig.~\ref{fig:phasediagram}(a), in good agreement with the HF calculation~\cite{soejima2025lambda}.
Further increasing $\lambda$ drives a second transition to the halo Wigner crystal, which is characterized by a vanishing Chern number but nontrivial eigenvalue under three-fold rotation~\cite{joy2023wigner,soejima2025lambda}.

For smaller $r_s$, increasing $\lambda$ stabilizes an antiferromagnetic spin Hall crystal (AFM SHC) within the spin-conserving HF approximation, with spin-resolved Chern numbers $C_{\uparrow/\downarrow}=\pm 1$.
To characterize the crystals in real space, we calculate the charge density $n(\bm{r})=\sum_{n\in\text{occ},\bm{k},\sigma}|\psi_{n,\bm{k},\sigma}(\bm{r})|^2$ and spin density $s_z(\bm{r})=\sum_{n\in\text{occ},\bm{k}}[|\psi_{n,\bm{k},\uparrow}(\bm{r})|^2-|\psi_{n,\bm{k},\downarrow}(\bm{r})|^2]$,
where $\psi_{n,\bm{k},\sigma}(\bm{r})$ is the HF wavefunction of band $n$ at wave vector $\bm{k}$ with spin $\sigma$ and the sums are over occupied HF bands.
While the AHC exhibits a fully spin-polarized triangular charge-density pattern [Fig.~\ref{fig:phasediagram}(b)], the AFM SHC forms a honeycomb structure consisting of two oppositely spin-polarized triangular sublattices [Fig.~\ref{fig:phasediagram}(c)], so that it too breaks time-reversal symmetry.
The AFM WC-to-SHC transition can be predicted by applying the same spin-resolved Berry curvature criterion as the WC-to-AHC transition to each spin sector, accounting for the smaller BZ of the spin-unpolarized crystal (see SM~\ref{app_sec_criterion} for details).
The predicted critical value $\lambda^{c,\nu=2}=1/\sqrt{2}$ [dotted line in Fig.~\ref{fig:phasediagram}(a)] agrees well with the spin-conserving HF results.
We note, however, that the AFM SHC is destabilized in favor of an antiferromagnetic state with in-plane magnetic order when the spin-conservation constraint is relaxed in the HF calculation (see discussion in SM~\ref{app_sec_spin_mixing}), the analog of the intervalley-coherent antiferromagnets found in twisted WSe$_2$~\cite{munoz2025twist,fischer2025theory}.

For $r_s\simeq 3$–$5$ and $\lambda \simeq 0.25-0.75$, increasing $\lambda$ drives a transition from the spin-polarized WC to the spin-unpolarized AFM WC, suggesting that finite quantum geometry can favor spin-unpolarized crystallization. 
A similar quantum geometric stabilization of spin-unpolarized Wigner crystals was reported in Ref.~\cite{ksxq-1l4q}.

{\em $\mathbb{Z}_2$ crystal---}The AFM crystals we have described break time-reversal symmetry through the spatial separation of opposite-spin states onto distinct sublattices, as shown in Fig.~\ref{fig:phasediagram}(c).
Thus, to realize the time-reversal symmetric $\mathbb{Z}_2$ topological insulating crystal, the short-range energy penalty for opposite-spin electrons must be suppressed. This can be achieved either by weakening the inter-spin repulsion or by softening the short-range component of the Coulomb interaction. 
Motivated by electronic systems with an underlying atomic lattice, we adopt the latter approach: coupling to lattice phonons can generate an effective attractive interaction that reduces the short-range Coulomb repulsion.

To this end, we propose a Holstein $\lambda$-jellium model where electrons governed by the single-particle Hamiltonian in Eq.~\eqref{eq:H0} interact via Coulomb interaction while coupling locally to Holstein phonons~\cite{holstein1959studies}. 
In the static limit, integrating out the dispersionless optical phonons generates a momentum-independent attraction, which screens the local on-site repulsion.
In the resulting phonon-mediated electron-electron interaction, the bare Coulomb interaction, $V(\bm{q})$, is replaced by
\begin{equation}\label{eq: effective interaction}
    v(\bm{q})=V(\bm{q})-r_g,
\end{equation}
where $r_g$ characterizes the electron-phonon coupling strength.
We project the total effective interaction, comprising the Coulomb repulsion and the phonon-mediated attraction, into the lower band of Eq.~\eqref{eq:H0}. The details of the derivation are given in the \textit{End Matter}. 

\begin{figure}[t]
    \centering
    \includegraphics[width=0.45\textwidth]{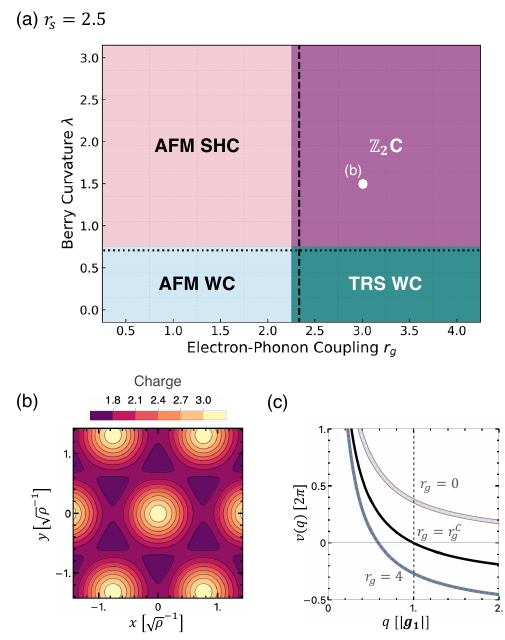}
    \caption{Holstein $\lambda$-jellium model. (a) Phase diagram at fixed $r_s =2.5$ as a function of $\lambda$ and $r_g$, which control the Berry curvature concentration and electron-phonon coupling strength, respectively. For small $r_g$, the phase diagram reproduces Fig.~\ref{fig:phasediagram}(a). Notably, at large $r_g$, the system supports spontaneous electronic crystallization without breaking time-reversal symmetry. The resulting Wigner crystal can be either topologically trivial at small $\lambda$ or exhibit a nontrivial $\mathbb{Z}_2$ index at larger $\lambda$. The vertical dashed line marks the critical coupling $r_g^C$ at which $v(|\bm g_1|)=0$, and the horizontal dotted line indicates the critical $\lambda^{c,\nu=2}$ estimated from the Berry-curvature criteria (SM~\ref{app_sec_criterion}). (b) Charge density of the $\mathbb{Z}_2$ crystal at the point indicated in (a). The spin-resolved densities are equal at every point in space, consistent with a crystal that preserves time-reversal symmetry. (c) Fourier transform $v(q)$ of the total effective interaction, which consists of the Coulomb repulsion and phonon-mediated attraction, for different values of $r_g$ ($r_g = 0.0$ corresponds to bare Coulomb); $q$ is in units of the reciprocal lattice vector of the spin-unpolarized crystal, $|\bm{g_{1}}|$. The colors of the curves correspond to the crystalline phases stabilized by the respective interaction potentials, following the color scheme in (a). The vertical dashed line indicates $q=|\bm g_{1}|$, and the black curve corresponds to the critical coupling $r_g^C$, at which $v(|\bm g_{1}|)=0$.}
    \label{fig:phononphasediagram}
\end{figure}

The resulting spin-conserving HF phase diagram is shown in Fig.~\ref{fig:phononphasediagram}(a).
We fix $r_s = 2.5$, within the spin-unpolarized region in Fig.~\ref{fig:phasediagram}(a).
Since $r_g = 0$ corresponds to the bare Coulomb interaction, the phase diagram at small $r_{g}$ is identical to Fig.~\ref{fig:phasediagram}(a), featuring an AFM WC at small $\lambda$ and AFM SHC at larger $\lambda$. 

Sufficient electron–phonon coupling enables a qualitatively different form of electronic crystallization: a crystal that breaks translation symmetry while preserving time-reversal symmetry. As $r_g$ increases, the AFM WC gives way to a non-spin-polarized, time-reversal-symmetric Wigner crystal (TRS WC), where each triangular lattice site is occupied by both spin species.
Indeed, the maximum local spin polarization, $\max_{\bm{r}}[s_z(\bm{r})]$, vanishes in the TRS WC, as shown in SM~\ref{app_sec_spin_polarization}.

The sought-after $\mathbb{Z}_2$C emerges by increasing the Berry curvature concentration, via the parameter $\lambda$, out of the TRS WC region.
The $\mathbb{Z}_2$C is time-reversal symmetric and has a topological $\mathbb{Z}_2$  invariant~\cite{kane2005Z2}, as confirmed by the Wilson-loop calculation~\cite{PhysRevB.84.075119} in SM \ref{app_sec_spin_mixing}.
The charge localizes in a triangular lattice, shown in
Fig.~\ref{fig:phononphasediagram}(b).
As required by time-reversal symmetry, the local spin polarization vanishes, as shown in SM~\ref{app_sec_spin_polarization}.
We have further confirmed that the $\mathbb{Z}_2$C phase is robust to fully unrestricted (non spin-conserving) HF, as shown in SM~\ref{app_sec_spin_mixing}.

To gain insight into the emergence of TRS crystals, we extend the perturbative approach of Refs.~\cite{crepel2025efficient,soejima2024anomalous}, which amounts to a single-shot HF calculation within each symmetry sector, restricted to high-symmetry momenta, to the spinful Holstein $\lambda$-jellium model (derivation in SM~\ref{app_sec_hsp_model}). 
The topological transitions with increasing $\lambda$ are determined by the same Berry curvature criterion discussed above for the time-reversal-breaking topological phases;
the critical value $\lambda^{c,\nu=2} = 1/\sqrt{2}$, indicated by the dotted line in Fig.~\ref{fig:phononphasediagram}(a), is in good agreement with the HF result.

The perturbative model also captures the new apsect of the phase diagram -- the competition between TRS-breaking and TRS-preserving states -- which is controlled by the Coulomb interaction between opposite spins. 
Within our analytical model, the time-reversal-symmetric phases onset when the effective interaction at the smallest reciprocal lattice vector of the emergent crystal becomes negative,
i.e., 
when $v(|\bm{g}_1|)<0$, where $v(q)$ is the Fourier transform of the effective interaction and $\bm{g}_{1}$ the smallest reciprocal lattice vector of the spin-unpolarized crystal. From Eq.~\eqref{eq: effective interaction}, this condition yields the critical electron-phonon coupling $r_g^C=2\pi/|\bm{g}_1|\simeq 2.33$, as shown by the dashed line in Fig.~\ref{fig:phononphasediagram}(a). Fig.~\ref{fig:phononphasediagram}(c) shows the Fourier-transformed interaction $v(q)$ for different electron-phonon coupling strengths $r_g$, showing how $v(|\bm{g}_{1}|)$ changes sign at the critical coupling $r_g^C$.

Physically, this transition originates from the Hartree coupling between the density modulations of the two spin species, whose sign is set by the first harmonic $v(|\bm g_1|)$. $v(|\bm g_1|)<0$ lowers the energy by locking the two spin crystals in phase, producing a triangular lattice with no local magnetic moment; for $v(|\bm g_1|)>0$, the two crystals instead shift out of phase, producing a honeycomb lattice whose two sublattices host opposite spins. To leading order, the sign of this term depends neither on $\lambda$ nor on the band dispersion, which explains why the boundary in Fig.~\ref{fig:phononphasediagram}(a) is vertical.
A detailed discussion is provided in SM~\ref{app_sec_hsp_model}.

We further confirm that TRS crystalline phases do not require the singular contact interaction of the Holstein model, but can also emerge from purely repulsive potentials with suppressed short-range repulsion (details in SM~\ref{app_sec_toy}).

{\em Effect of band dispersion on spin polarization---}
Wigner crystallization has traditionally been studied in the context of the two-dimensional electron gas, where the kinetic energy is governed by a parabolic $k^2$ dispersion, as in Eq.~\eqref{eq:H0}. However, 2D materials, such as multilayer graphene, can exhibit substantially different momentum dependence.
This motivates us to investigate how different band dispersions affect the energetics and spin polarization of Wigner crystals. As a representative example, we replace the parabolic $k^2$ dispersion with a quartic $k^4$ dispersion, which is flatter near the band minimum. To compare the two dispersions on equal footing, we introduce an effective dimensionless interaction parameter following Refs.~\cite{PhysRevB.103.125146,li2022tunable},
$r_{s,\nu}^{\mathrm{eff}}=U(a_\nu)/E_{\mathrm{kin}}(k_{F,\nu})$, defined as the ratio of the interaction energy at the characteristic interparticle distance $a_\nu$ to the kinetic energy at the Fermi wave vector $k_{F,\nu}$ (see SM~\ref{app_sec_n2_vs_n4} for details).

\begin{figure}[t]
    \centering
    \includegraphics[width=0.4\textwidth]{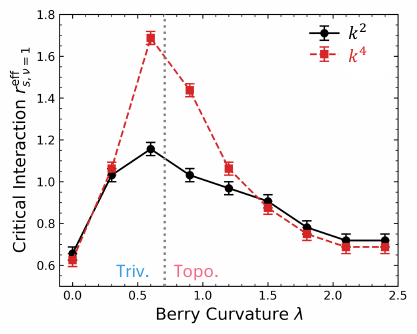}
    \caption{Critical effective interaction strength $r_{s,\nu = 1}^{\mathrm{eff}}$ for the transition between spin-polarized and spin-unpolarized states, as a function of $\lambda$. Black and red lines correspond to the $\lambda$-jellium models with $k^2$ and $k^4$ dispersions, respectively. Error bars indicate the resolution of the parameter grid used in the calculations. The vertical dotted line indicates the AFM WC-AFM SHC phase boundary estimated using the Berry-curvature criteria $\lambda^{c,\nu=2}$.}
    \label{fig:cri_eff_rs}
\end{figure}

Fig.~\ref{fig:cri_eff_rs} compares the critical values of $r_{s,\nu=1}^{\mathrm{eff}}$ separating spin-polarized and spin-unpolarized crystalline states as a function of $\lambda$, for the bare Coulomb interaction. (The phase diagram for each dispersion is shown in SM~\ref{app_sec_n2_vs_n4}.) 
Above the critical value, the spin-polarized state becomes the ground state, while the spin-unpolarized state is favored below it. For $0.5\lesssim\lambda\lesssim1.5$, the critical interaction strength is larger for the $k^4$ dispersion than for the $k^2$ dispersion, indicating that the $k^4$ dispersion extends the stability region of spin-unpolarized crystalline states. 
The enhancement extends across the critical value of $\lambda$ at which the crystalline states undergo a topological transition.
Thus, nonparabolic band dispersions may provide an additional route toward stabilizing time-reversal-symmetric electronic crystals.

{\em Relevance to real materials---}
Although our calculations are based on the $\lambda$-jellium model, the underlying ingredients may also be present in real materials.  Multilayer graphene systems, where the band dispersion can become very flat and  Berry curvature is concentrated near the band minimum, provide a promising setting for exploring such physics.
However, there are a few important differences between multilayer graphene and our model.
First, multilayer graphene subject to a displacement field can have a nonmonotonic dispersion, 
which provides a distinct setting for Wigner crystallization that has been the subject of much recent work~\cite{han2026evidence,nguyen2026coexisting,zhou2026competing,kalantre2026fermiology,dong2026crystals,abouelkomsan2026rhombohedral,deng2026metallic,guerci2026quantum}.
Second, graphene has full $SU(2)$ spin symmetry, while our model has a reduced $U(1)$ symmetry.  
We leave the interesting question of time-reversal-preserving crystals in systems with $SU(2)$ symmetry to future work.
Finally, to realize the $\mathbb{Z}_2$ crystal requires sufficiently strong short-range screening of the Coulomb repulsion, e.g., as provided by electron-phonon coupling in our model. Whether this is satisfied in multilayer graphene requires a microscopic evaluation of its effective interactions. 

Monolayer transition-metal dichalcogenides (TMD) provide a promising platform for conventional Wigner crystallization, where the effects of Berry curvature are expected to be weak. In contrast, twisted TMD homobilayers offer a complementary setting featuring flat bands with nontrivial Berry curvature~\cite{wu2019topological,devakul2021magic,crepel2024bridging} and approximate $U(1)$ symmetry. Their spin--valley locking realizes the same time-reversal structure as our model, and systematic surveys provide continuum models and valley Chern numbers for many candidate homobilayers~\cite{nakatsuji2025high}.
Although the moir\'e lattice explicitly breaks continuous translation symmetry, interactions can drive additional charge ordering within the moir\'e unit cell, giving rise to a generalized Wigner crystal (GWC)~\cite{tang2020simulation,regan2020mott,xu2020correlated,PhysRevB.103.125146,kaushal2022magnetic,PhysRevB.107.235131,shen2026quantum,morales2026non}.
Magnetically ordered GWCs~\cite{kaushal2022magnetic,PhysRevB.107.235131} and even spin Hall crystalline states~\cite{shen2026quantum} have been proposed in twisted TMD systems. Such states could provide a platform for realizing the time-reversal-symmetric topological crystal discussed here, with topology inherited from the underlying moir\'e bands.

Beyond moir\'e and 2D materials, thin films of bulk materials with strong spin-orbit coupling may also be a promising setting to explore topological time-reversal-symmetric Wigner crystals. For example, unconventional zero-field Wigner crystals have been reported in thin films of Cd$_3$As$_2$~\cite{munyan2024evidence}. Their suppression by an applied magnetic field suggests that these crystals are not ferromagnetically polarized. The band structure and topology of Cd$_3$As$_2$ thin films can be tuned by film thickness and in-plane magnetic fields~\cite{PhysRevLett.131.046601,PhysRevB.109.155408,PhysRevLett.130.046201}. Moreover, inversion-symmetry breaking induced by a perpendicular displacement field or heterostructure engineering may introduce Rashba spin-orbit coupling, which is known to favor unconventional WC orders~\cite{PhysRevB.85.035116,PhysRevB.89.155103}. Exploring the interplay between Rashba spin-orbit coupling, band quantum geometry, and topological Wigner crystallization in these systems is an interesting future direction.

{\em Discussion---}
We propose the $\mathbb{Z}_2$ crystal, a time-reversal-symmetric topological Wigner crystal, as a new type of topological crystal that may be realized in a spinful generalization of the $\lambda$-jellium model. Its stability follows from three simple criteria: a negative spin-flip gap of the ferromagnet favors spin-unpolarized crystallization, a negative effective interaction at the smallest reciprocal lattice vector enforces time-reversal symmetry, and sufficient Berry curvature in the crystalline Brillouin zone makes the crystal topological.

Experimentally, the $\mathbb{Z}_2$C would combine crystalline order (seen in STM) and helical edge conduction (measured by nonlocal transport or microwave impedance microscopy) with the absence of local magnetism (evidenced by spin-polarized STM or SQUID-on-tip magnetometry).

We have proposed short-range screening of the Coulomb interaction, mediated by electron-phonon coupling, as a key mechanism for stabilizing the $\mathbb{Z}_2$C against competing antiferromagnetic phases with spatially separated spin lattices. However, this mechanism is not unique: other interactions that produce an effective potential satisfying $v(|\bm g_1|)<0$ may also stabilize the $\mathbb{Z}_2$C. Possible candidate mechanisms include electron-exciton~\cite{PhysRevB.7.1020,PhysRevLett.133.226903} and electron-plasmon~\cite{doi:10.1143/JPSJ.45.786} coupling.

While previous quantum Monte Carlo studies of the 2DEG suggest that spin-unpolarized Wigner crystals are difficult to stabilize, the conclusions need not carry over to the present model, where band dispersion, nontrivial quantum geometry, and short-range screening can substantially modify the competition between ordered phases. Thus, time-reversal-symmetric topological crystals may remain viable beyond the Hartree–Fock approximation, a possibility that future quantum Monte Carlo calculations will be important to assess.

Finally, we restricted our Hartree–Fock calculations to crystalline states with a triangular Bravais lattice. Previous studies in the 2DEG have demonstrated the stability of stripe-ordered antiferromagnetic Wigner crystals~\cite{drummond2009phase}, suggesting the possibility of a stripe-ordered AFM SHC. Exploring such symmetry-breaking topological crystalline states would be an interesting direction for future work.

{\em Acknowledgements---}The authors thank Nicol\'as Morales-Dur\'an, Conor Smith, and Shiwei Zhang for informative discussions.
N.N. acknowledges support from the JSPS Overseas Research Fellowship. 
M.N.Y.L. acknowledges support from the National Science Foundation under the Columbia MRSEC on Precision-Assembled Quantum Materials (PAQM), Grant No. DMR-2011738.
L.C. and J.C. acknowledge support from the Air Force Office of Scientific Research under Grant No. FA9550-24-1-0222.  
V.C. remercie du Conseil de recherches en sciences naturelles et en génie du Canada (CRSNG) pour son soutien / V.C. acknowledges the support of the Natural Sciences and Engineering Research Council of Canada (NSERC) [RGPIN-2026-07726]. L.C. and J.C. acknowledge the hospitality of the Aspen Center for Physics, which is supported by NSF grant No. PHY-2210452 and by a grant from the Simons Foundation (1161654, Troyer).
The Flatiron Institute is a division of the Simons Foundation. This research was made possible in part through support from Compute Ontario (computeontario.ca) and the Digital Research Alliance of Canada (alliancecan.ca), through the rrg-vcrepel Research Group Resources allocation (RRG 2026).

\bibliography{bib}

@article{chen_qgd,
  title = {Quantum-Geometric Dipole: A Topological Boost to Flavor Ferromagnetism in Flat Bands},
  author = {Chen, Lei and Ghorashi, Sayed Ali Akbar and Cano, Jennifer and Cr{\'e}pel, Valentin},
  journal = {Phys. Rev. Lett.},
  volume = {136},
  issue = {18},
  pages = {186602},
  numpages = {9},
  year = {2026},
  month = {May},
  publisher = {American Physical Society},
  doi = {10.1103/qbg3-3yxv},
  url = {https://link.aps.org/doi/10.1103/qbg3-3yxv}
}

@article{hu_fm,
  title = {Ferromagnetism versus Antiferromagnetism in Narrow-Band Systems: Competition between Quantum Geometry and Band Dispersion},
  author = {Hu, Haoyu and Vafek, Oskar and Haule, Kristjan and Bernevig, B. Andrei},
  journal = {Phys. Rev. Lett.},
  volume = {136},
  issue = {25},
  pages = {256505},
  numpages = {11},
  year = {2026},
  month = {Jun},
  publisher = {American Physical Society},
  doi = {10.1103/zdyq-3m9x},
  url = {https://link.aps.org/doi/10.1103/zdyq-3m9x}
}

@article{crepel2025efficient,
  title={Efficient prediction of superlattice and anomalous miniband topology from quantum geometry},
  author={Cr{\'e}pel, Valentin and Cano, Jennifer},
  journal={Physical Review X},
  volume={15},
  number={1},
  pages={011004},
  year={2025},
  publisher={APS},
  doi = {10.1103/PhysRevX.15.011004},
  url = {https://link.aps.org/doi/10.1103/PhysRevX.15.011004}
}

@article{soejima2025lambda,
  title = {$\lambda$-Jellium Model for the Anomalous {Hall} Crystal},
  author = {Soejima, Tomohiro and Dong, Junkai and Vishwanath, Ashvin and Parker, Daniel E.},
  journal = {Phys. Rev. Lett.},
  volume = {135},
  issue = {18},
  pages = {186505},
  numpages = {7},
  year = {2025},
  month = {Oct},
  publisher = {American Physical Society},
  doi = {10.1103/x53d-12s6},
  url = {https://link.aps.org/doi/10.1103/x53d-12s6}
}

@article{dong2024anomalous,
  title={Anomalous {Hall} crystals in rhombohedral multilayer graphene. I. Interaction-driven {Chern} bands and fractional quantum {Hall} states at zero magnetic field},
  author={Dong, Junkai and Wang, Taige and Wang, Tianle and Soejima, Tomohiro and Zaletel, Michael P and Vishwanath, Ashvin and Parker, Daniel E},
  journal={Physical Review Letters},
  volume={133},
  number={20},
  pages={206503},
  year={2024},
  publisher={APS}
}

@article{tanatar1989ground,
  title={Ground state of the two-dimensional electron gas},
  author={Tanatar, B and Ceperley, David M},
  journal={Physical Review B},
  volume={39},
  number={8},
  pages={5005},
  year={1989},
  publisher={APS}
}

@article{attaccalite2002correlation,
  title={Correlation energy and spin polarization in the {2D} electron gas},
  author={Attaccalite, Claudio and Moroni, Saverio and Gori-Giorgi, Paola and Bachelet, Giovanni B},
  journal={Physical review letters},
  volume={88},
  number={25},
  pages={256601},
  year={2002},
  publisher={APS}
}

@article{drummond2009phase,
  title={Phase diagram of the low-density two-dimensional homogeneous electron gas},
  author={Drummond, ND and Needs, RJ},
  journal={Physical review letters},
  volume={102},
  number={12},
  pages={126402},
  year={2009},
  publisher={APS}
}

@article{zeng2024sublattice,
  title={Sublattice structure and topology in spontaneously crystallized electronic states},
  author={Zeng, Yongxin and Guerci, Daniele and Cr{\'e}pel, Valentin and Millis, Andrew J and Cano, Jennifer},
  journal={Physical Review Letters},
  volume={132},
  number={23},
  pages={236601},
  year={2024},
  publisher={APS}
}

@article{joy2025chiral,
  title={Chiral {Wigner} crystal phases induced by {Berry} curvature},
  author={Joy, Sandeep and Levitov, Leonid and Skinner, Brian},
  journal={Physical Review Letters},
  volume={135},
  number={25},
  pages={256502},
  year={2025},
  publisher={APS}
}

@article{joy2023wigner,
  title={Wigner crystallization in {Bernal} bilayer graphene},
  author={Joy, Sandeep and Skinner, Brian},
  journal={arXiv preprint arXiv:2310.07751},
  year={2023}
}

@article{shen2026quantum,
  title={Quantum spin {Hall} crystals at fractional filling of twisted {MoTe$_2$}},
  author={Shen, Xiaoyang and Perea-Causin, Raul and Ekman, Christopher and Wang, Jiong-Hao and Liu, Hui and Bergholtz, Emil J},
  journal={arXiv preprint arXiv:2608.24989},
  year={2026}
}

@article{holstein1959studies,
  title={Studies of polaron motion: Part {I}. The molecular-crystal model},
  author={Holstein, Th},
  journal={Annals of Physics},
  volume={8},
  number={3},
  pages={325--342},
  year={1959},
  publisher={Elsevier}
}

@article{desrochers2026electronic,
  title={Electronic crystal phases in the presence of nonuniform Berry curvature and tunable Berry flux: The $\lambda$ N-jellium model},
  author={Desrochers, F{\'e}lix and Huxford, Joe and Hirsbrunner, Mark R and Kim, Yong Baek},
  journal={Physical Review B},
  volume={113},
  number={4},
  pages={045148},
  year={2026},
  publisher={APS}
}

@article{desrochers2026superconductivity,
  title={Superconductivity in the Metallic Wigner Crystals of Rhombohedral Graphene: Possible Realization of an Electronic Supersolid},
  author={Desrochers, F{\'e}lix and Hirsbrunner, Mark R and Kim, Yong Baek and Vishwanath, Ashvin},
  journal={arXiv preprint arXiv:2611.10117},
  year={2026}
}

@article{nakatsuji2025high,
  title={High-throughput discovery of moir$\backslash$'e homobilayers guided by topology and energetics},
  author={Nakatsuji, Naoto and Cano, Jennifer and Cr{\'e}pel, Valentin},
  journal={arXiv preprint arXiv:2512.15851},
  year={2025}
}

@article{froese2026influence,
  title={The influence of quantum geometry on the phase boundary and collective excitations of electron liquids and crystals},
  author={Froese, Paul and Hirsbrunner, Mark R and Kim, Yong Baek},
  journal={arXiv preprint arXiv:2609.04330},
  year={2026}
}

@article{hirsbrunner2026topological,
  title={Topological phonons in anomalous Hall crystals},
  author={Hirsbrunner, Mark R and Desrochers, F{\'e}lix and Huxford, Joe and Kim, Yong Baek},
  journal={Physical Review B},
  volume={114},
  number={4},
  pages={045119},
  year={2026},
  publisher={APS}
}

@article{munoz2025twist,
  title={Twist-angle evolution of the intervalley-coherent antiferromagnet in twisted WSe 2},
  author={Mu{\~n}oz-Segovia, Daniel and Cr{\'e}pel, Valentin and Queiroz, Raquel and Millis, Andrew J},
  journal={Physical Review B},
  volume={112},
  number={8},
  pages={085111},
  year={2025},
  publisher={APS}
}

@article{fischer2025theory,
  title={Theory of intervalley-coherent AFM order and topological superconductivity in tWSe 2},
  author={Fischer, Ammon and Klebl, Lennart and Cr{\'e}pel, Valentin and Ryee, Siheon and Rubio, Angel and Xian, Lede and Wehling, Tim O and Georges, Antoine and Kennes, Dante M and Millis, Andrew J},
  journal={Physical Review X},
  volume={15},
  number={4},
  pages={041055},
  year={2025},
  publisher={APS}
}

@article{smith2024unified,
  title = {Unified Variational Approach Description of Ground-State Phases of the Two-Dimensional Electron Gas},
  author = {Smith, Conor and Chen, Yixiao and Levy, Ryan and Yang, Yubo and Morales, Miguel A. and Zhang, Shiwei},
  journal = {Phys. Rev. Lett.},
  volume = {133},
  issue = {26},
  pages = {266504},
  numpages = {6},
  year = {2024},
  month = {Dec},
  publisher = {American Physical Society},
  doi = {10.1103/PhysRevLett.133.266504},
  url = {https://link.aps.org/doi/10.1103/PhysRevLett.133.266504}
}

@article{azadi2024quantum,
  title = {Quantum {Monte Carlo} study of the phase diagram of the two-dimensional uniform electron liquid},
  author = {Azadi, Sam and Drummond, N. D. and Vinko, Sam M.},
  journal = {Phys. Rev. B},
  volume = {110},
  issue = {24},
  pages = {245145},
  numpages = {10},
  year = {2024},
  month = {Dec},
  publisher = {American Physical Society},
  doi = {10.1103/PhysRevB.110.245145},
  url = {https://link.aps.org/doi/10.1103/PhysRevB.110.245145}
}

@article{soejima2024anomalous,
  title = {Anomalous {Hall} crystals in rhombohedral multilayer graphene. II. General mechanism and a minimal model},
  author = {Soejima, Tomohiro and Dong, Junkai and Wang, Taige and Wang, Tianle and Zaletel, Michael P. and Vishwanath, Ashvin and Parker, Daniel E.},
  journal = {Phys. Rev. B},
  volume = {110},
  issue = {20},
  pages = {205124},
  numpages = {20},
  year = {2024},
  month = {Nov},
  publisher = {American Physical Society},
  doi = {10.1103/PhysRevB.110.205124},
  url = {https://link.aps.org/doi/10.1103/PhysRevB.110.205124}
}

@article{kane2005Z2,
  title = {${Z}_{2}$ Topological Order and the Quantum Spin {Hall} Effect},
  author = {Kane, C. L. and Mele, E. J.},
  journal = {Phys. Rev. Lett.},
  volume = {95},
  issue = {14},
  pages = {146802},
  numpages = {4},
  year = {2005},
  month = {Sep},
  publisher = {American Physical Society},
  doi = {10.1103/PhysRevLett.95.146802},
  url = {https://link.aps.org/doi/10.1103/PhysRevLett.95.146802}
}

@article{munyan2024evidence,
  title = {Evidence of Zero-Field {Wigner} Solids in Ultrathin Films of Cadmium Arsenide},
  author = {Munyan, Simon and Ahadi, Sina and Guo, Binghao and Rashidi, Arman and Stemmer, Susanne},
  journal = {Phys. Rev. X},
  volume = {14},
  issue = {4},
  pages = {041037},
  numpages = {6},
  year = {2024},
  month = {Nov},
  publisher = {American Physical Society},
  doi = {10.1103/PhysRevX.14.041037},
  url = {https://link.aps.org/doi/10.1103/PhysRevX.14.041037}
}

@article{crepel2024bridging,
  title={Bridging the small and large in twisted transition metal dichalcogenide homobilayers: A tight binding model capturing orbital interference and topology across a wide range of twist angles},
  author={Cr{\'e}pel, Valentin and Millis, Andrew},
  journal={Physical Review Research},
  volume={6},
  number={3},
  pages={033127},
  year={2024},
  publisher={APS}
}

@article{wu2019topological,
  title={Topological insulators in twisted transition metal dichalcogenide homobilayers},
  author={Wu, Fengcheng and Lovorn, Timothy and Tutuc, Emanuel and Martin, Ivar and MacDonald, Allan H},
  journal={Physical review letters},
  volume={122},
  number={8},
  pages={086402},
  year={2019},
  publisher={APS}
}

@article{devakul2021magic,
  title={Magic in twisted transition metal dichalcogenide bilayers},
  author={Devakul, Trithep and Cr{\'e}pel, Valentin and Zhang, Yang and Fu, Liang},
  journal={Nature communications},
  volume={12},
  number={1},
  pages={6730},
  year={2021},
  publisher={Nature Publishing Group UK, London}
}

@article{PhysRevB.103.125146,
  title = {Generalized {Wigner} crystallization in moir\'e materials},
  author = {Padhi, Bikash and Chitra, R. and Phillips, Philip W.},
  journal = {Phys. Rev. B},
  volume = {103},
  issue = {12},
  pages = {125146},
  numpages = {12},
  year = {2021},
  month = {Mar},
  publisher = {American Physical Society},
  doi = {10.1103/PhysRevB.103.125146},
  url = {https://link.aps.org/doi/10.1103/PhysRevB.103.125146}
}

@article{li2022tunable,
  title={Tunable quantum criticalities in an isospin extended {Hubbard} model simulator},
  author={Li, Qiao and Cheng, Bin and Chen, Moyu and Xie, Bo and Xie, Yongqin and Wang, Pengfei and Chen, Fanqiang and Liu, Zenglin and Watanabe, Kenji and Taniguchi, Takashi and others},
  journal={Nature},
  volume={609},
  number={7927},
  pages={479--484},
  year={2022},
  publisher={Nature Publishing Group UK, London}
}

@article{ksxq-1l4q,
  title = {Spin-Triplet Paired {Wigner} Crystal Stabilized by Quantum Geometry},
  author = {Zverevich, Dmitry and Levchenko, Alex and Esterlis, Ilya},
  journal = {Phys. Rev. Lett.},
  volume = {137},
  issue = {3},
  pages = {036506},
  numpages = {8},
  year = {2026},
  month = {Jul},
  publisher = {American Physical Society},
  doi = {10.1103/ksxq-1l4q},
  url = {https://link.aps.org/doi/10.1103/ksxq-1l4q}
}

@article{PhysRevB.39.9397,
  title = {Extended Hubbard model in two dimensions},
  author = {Zhang, Y. and Callaway, J.},
  journal = {Phys. Rev. B},
  volume = {39},
  issue = {13},
  pages = {9397--9404},
  numpages = {0},
  year = {1989},
  month = {May},
  publisher = {American Physical Society},
  doi = {10.1103/PhysRevB.39.9397},
  url = {https://link.aps.org/doi/10.1103/PhysRevB.39.9397}
}

@article{PhysRevB.48.7140,
  title = {Theory of the extended {Hubbard} model at half filling},
  author = {Yan, Xin-Zhong},
  journal = {Phys. Rev. B},
  volume = {48},
  issue = {10},
  pages = {7140--7147},
  numpages = {0},
  year = {1993},
  month = {Sep},
  publisher = {American Physical Society},
  doi = {10.1103/PhysRevB.48.7140},
  url = {https://link.aps.org/doi/10.1103/PhysRevB.48.7140}
}

@article{dong2024stability,
  title={Stability of anomalous {Hall} crystals in multilayer rhombohedral graphene},
  author={Dong, Zhihuan and Patri, Adarsh S and Senthil, T},
  journal={Physical Review B},
  volume={110},
  number={20},
  pages={205130},
  year={2024},
  publisher={APS}
}

@article{PhysRevLett.131.046601,
  title = {Zeeman Field-Induced Two-Dimensional Weyl Semimetal Phase in Cadmium Arsenide},
  author = {Guo, Binghao and Miao, Wangqian and Huang, Victor and Lygo, Alexander C. and Dai, Xi and Stemmer, Susanne},
  journal = {Phys. Rev. Lett.},
  volume = {131},
  issue = {4},
  pages = {046601},
  numpages = {6},
  year = {2023},
  month = {Jul},
  publisher = {American Physical Society},
  doi = {10.1103/PhysRevLett.131.046601},
  url = {https://link.aps.org/doi/10.1103/PhysRevLett.131.046601}
}

@article{PhysRevB.109.155408,
  title = {Engineering the in-plane anomalous Hall effect in ${\mathrm{Cd}}_{3}{\mathrm{As}}_{2}$ thin films},
  author = {Miao, Wangqian and Guo, Binghao and Stemmer, Susanne and Dai, Xi},
  journal = {Phys. Rev. B},
  volume = {109},
  issue = {15},
  pages = {155408},
  numpages = {8},
  year = {2024},
  month = {Apr},
  publisher = {American Physical Society},
  doi = {10.1103/PhysRevB.109.155408},
  url = {https://link.aps.org/doi/10.1103/PhysRevB.109.155408}
}

@article{PhysRevLett.130.046201,
  title = {Two-Dimensional Topological Insulator State in Cadmium Arsenide Thin Films},
  author = {Lygo, Alexander C. and Guo, Binghao and Rashidi, Arman and Huang, Victor and Cuadros-Romero, Pablo and Stemmer, Susanne},
  journal = {Phys. Rev. Lett.},
  volume = {130},
  issue = {4},
  pages = {046201},
  numpages = {6},
  year = {2023},
  month = {Jan},
  publisher = {American Physical Society},
  doi = {10.1103/PhysRevLett.130.046201},
  url = {https://link.aps.org/doi/10.1103/PhysRevLett.130.046201}
}

@article{PhysRevB.85.035116,
  title = {Electronic liquid crystalline phases in a spin-orbit coupled two-dimensional electron gas},
  author = {Berg, Erez and Rudner, Mark S. and Kivelson, Steven A.},
  journal = {Phys. Rev. B},
  volume = {85},
  issue = {3},
  pages = {035116},
  numpages = {11},
  year = {2012},
  month = {Jan},
  publisher = {American Physical Society},
  doi = {10.1103/PhysRevB.85.035116},
  url = {https://link.aps.org/doi/10.1103/PhysRevB.85.035116}
}

@article{PhysRevB.89.155103,
  title = {Wigner crystal of a two-dimensional electron gas with a strong spin-orbit interaction},
  author = {Silvestrov, P. G. and Entin-Wohlman, O.},
  journal = {Phys. Rev. B},
  volume = {89},
  issue = {15},
  pages = {155103},
  numpages = {7},
  year = {2014},
  month = {Apr},
  publisher = {American Physical Society},
  doi = {10.1103/PhysRevB.89.155103},
  url = {https://link.aps.org/doi/10.1103/PhysRevB.89.155103}
}

@article{han2026evidence,
  title={Evidence of metallic {Wigner} crystal in rhombohedral graphene},
  author={Han, Tonghang and Butler, Jackson P and Ye, Shenyong and Hua, Zhenqi and Dutta, Surajit and Hadjri, Zach and Wu, Zhenghan and Yang, Jixiang and Seo, Junseok and Pattanakanvijit, Phatthanon and others},
  journal={arXiv preprint arXiv:2604.00113},
  year={2026}
}

@article{zhou2026competing,
  title={Competing Orders Driven by {Wigner} Crystal Phase in Rhombohedral Graphene},
  author={Zhou, Zekang and Kr{\"o}tzsch, Kilian and Ayache, Rapha{\"e}l and Li, Yonggen and Joy, Sandeep and Watanabe, Kenji and Taniguchi, Takashi and Heiblum, Moty and Roulleau, Preden and Banerjee, Mitali},
  journal={arXiv preprint arXiv:2607.15014},
  year={2026}
}

@article{kalantre2026fermiology,
  title={Fermiology and the candidate chiral superconductor in rhombohedral tetralayer graphene},
  author={Kalantre, Sandesh S and Alexander, Ben H and May-Mann, Julian and Herzog-Arbeitman, Jonah and Hocking, Marisa and Cao, Qingrui and Watanabe, Kenji and Taniguchi, Takashi and Goldhaber-Gordon, David and Mannix, Andrew J and others},
  journal={arXiv preprint arXiv:2606.05356},
  year={2026}
}

@article{nguyen2026coexisting,
  title={Coexisting Charge Density Wave and Superconducting Order in Quantizing Magnetic Fields},
  author={Nguyen, Ron Q and Qin, Peiyu and Wu, Hai-Tian and Mishra, Sparsh and Wolf, Tobias and Roll, Joseph and Morissette, Erin and Zhang, Naiyuan J and Alkidim, Sarah and Watanabe, Kenji and others},
  journal={arXiv preprint arXiv:2607.05039},
  year={2026}
}

@article{dong2026crystals,
  title = {Crystals Caught Doping: Metallic Wigner Crystals in Rhombohedral Graphene},
  author = {Dong, Junkai and Soejima, Tomohiro and Parker, Daniel E. and Vishwanath, Ashvin},
  journal = {Phys. Rev. Lett.},
  volume = {137},
  issue = {23},
  pages = {236501},
  numpages = {10},
  year = {2026},
  month = {Nov},
  publisher = {American Physical Society},
  doi = {10.1103/qg7j-1z28},
  url = {https://link.aps.org/doi/10.1103/qg7j-1z28}
}

@article{abouelkomsan2026rhombohedral,
  title={Rhombohedral Graphene: A Tale of Many Crystals},
  author={Abouelkomsan, Ahmed and Gaggioli, Filippo and Guerci, Daniele and Fu, Liang},
  journal={arXiv preprint arXiv:2608.00167},
  year={2026}
}

@article{deng2026metallic,
  title={Metallic electron crystals in rhombohedral graphene as a bridge to twisted {WSe$_2$}},
  author={Deng, Wentai and Li, Chenyuan and Nakatsuji, Naoto and Xie, Fang and Chen, Lei and Si, Qimiao and Cano, Jennifer},
  journal={arXiv preprint arXiv:2610.20553},
  year={2026}
}

@article{guerci2026quantum,
  title={Quantum Oscillations across Hole Crystallization in Rhombohedral Graphene},
  author={Guerci, Daniele and Rossi, Enrico},
  journal={arXiv preprint arXiv:2610.27134},
  year={2026}
}

@article{PhysRev.46.1002,
  title = {On the Interaction of Electrons in Metals},
  author = {Wigner, E.},
  journal = {Phys. Rev.},
  volume = {46},
  issue = {11},
  pages = {1002--1011},
  numpages = {0},
  year = {1934},
  month = {Dec},
  publisher = {American Physical Society},
  doi = {10.1103/PhysRev.46.1002},
  url = {https://link.aps.org/doi/10.1103/PhysRev.46.1002}
}

@article{PhysRevLett.42.795,
  title = {Evidence for a Liquid-to-Crystal Phase Transition in a Classical, Two-Dimensional Sheet of Electrons},
  author = {Grimes, C. C. and Adams, G.},
  journal = {Phys. Rev. Lett.},
  volume = {42},
  issue = {12},
  pages = {795--798},
  numpages = {0},
  year = {1979},
  month = {Mar},
  publisher = {American Physical Society},
  doi = {10.1103/PhysRevLett.42.795},
  url = {https://link.aps.org/doi/10.1103/PhysRevLett.42.795}
}

@article{PhysRevLett.60.2765,
  title = {Observation of a Magnetically Induced {Wigner} Solid},
  author = {Andrei, E. Y. and Deville, G. and Glattli, D. C. and Williams, F. I. B. and Paris, E. and Etienne, B.},
  journal = {Phys. Rev. Lett.},
  volume = {60},
  issue = {26},
  pages = {2765--2768},
  numpages = {0},
  year = {1988},
  month = {Jun},
  publisher = {American Physical Society},
  doi = {10.1103/PhysRevLett.60.2765},
  url = {https://link.aps.org/doi/10.1103/PhysRevLett.60.2765}
}

@article{PhysRevB.84.075119,
  title = {Equivalent expression of ${\mathbb{Z}}_{2}$ topological invariant for band insulators using the non-{Abelian} {Berry} connection},
  author = {Yu, Rui and Qi, Xiao Liang and Bernevig, Andrei and Fang, Zhong and Dai, Xi},
  journal = {Phys. Rev. B},
  volume = {84},
  issue = {7},
  pages = {075119},
  numpages = {12},
  year = {2011},
  month = {Aug},
  publisher = {American Physical Society},
  doi = {10.1103/PhysRevB.84.075119},
  url = {https://link.aps.org/doi/10.1103/PhysRevB.84.075119}
}

@article{tang2020simulation,
  title={Simulation of {Hubbard} model physics in {WSe2/WS2} moir{\'e} superlattices},
  author={Tang, Yanhao and Li, Lizhong and Li, Tingxin and Xu, Yang and Liu, Song and Barmak, Katayun and Watanabe, Kenji and Taniguchi, Takashi and MacDonald, Allan H and Shan, Jie and others},
  journal={Nature},
  volume={579},
  number={7799},
  pages={353--358},
  year={2020},
  publisher={Nature Publishing Group UK, London}
}

@article{regan2020mott,
  title={Mott and generalized {Wigner} crystal states in {WSe2/WS2} moir{\'e} superlattices},
  author={Regan, Emma C and Wang, Danqing and Jin, Chenhao and Bakti Utama, M Iqbal and Gao, Beini and Wei, Xin and Zhao, Sihan and Zhao, Wenyu and Zhang, Zuocheng and Yumigeta, Kentaro and others},
  journal={Nature},
  volume={579},
  number={7799},
  pages={359--363},
  year={2020},
  publisher={Nature Publishing Group UK, London}
}

@article{xu2020correlated,
  title={Correlated insulating states at fractional fillings of moir{\'e} superlattices},
  author={Xu, Yang and Liu, Song and Rhodes, Daniel A and Watanabe, Kenji and Taniguchi, Takashi and Hone, James and Elser, Veit and Mak, Kin Fai and Shan, Jie},
  journal={Nature},
  volume={587},
  number={7833},
  pages={214--218},
  year={2020},
  publisher={Nature Publishing Group UK, London}
}

@article{kaushal2022magnetic,
  title={Magnetic ground states of honeycomb lattice {Wigner} crystals},
  author={Kaushal, Nitin and Morales-Dur{\'a}n, Nicol{\'a}s and MacDonald, Allan H and Dagotto, Elbio},
  journal={Communications Physics},
  volume={5},
  number={1},
  pages={289},
  year={2022},
  publisher={Nature Publishing Group UK, London}
}

@article{PhysRevB.107.235131,
  title = {Magnetism and quantum melting in moir\'e-material {Wigner} crystals},
  author = {Morales-Dur{\'a}n, Nicol{\'a}s and Potasz, Pawel and MacDonald, Allan H.},
  journal = {Phys. Rev. B},
  volume = {107},
  issue = {23},
  pages = {235131},
  numpages = {11},
  year = {2023},
  month = {Jun},
  publisher = {American Physical Society},
  doi = {10.1103/PhysRevB.107.235131},
  url = {https://link.aps.org/doi/10.1103/PhysRevB.107.235131}
}

@article{doi:10.1143/JPSJ.45.786,
author = {Takada ,Yasutami},
title = {Plasmon Mechanism of Superconductivity in Two- and Three-Dimensional Electron Systems},
journal = {Journal of the Physical Society of Japan},
volume = {45},
number = {3},
pages = {786-794},
year = {1978},
doi = {10.1143/JPSJ.45.786},
URL = { 
        https://doi.org/10.1143/JPSJ.45.786
},
eprint = { 
https://doi.org/10.1143/JPSJ.45.786
}
}

@article{PhysRevB.7.1020,
  title = {Model for an Exciton Mechanism of Superconductivity},
  author = {Allender, David and Bray, James and Bardeen, John},
  journal = {Phys. Rev. B},
  volume = {7},
  issue = {3},
  pages = {1020--1029},
  numpages = {0},
  year = {1973},
  month = {Feb},
  publisher = {American Physical Society},
  doi = {10.1103/PhysRevB.7.1020},
  url = {https://link.aps.org/doi/10.1103/PhysRevB.7.1020}
}

@article{PhysRevLett.133.226903,
  title = {Superconductivity Induced by Strong Electron-Exciton Coupling in Doped Atomically Thin Semiconductor Heterostructures},
  author = {von Milczewski, Jonas and Chen, Xin and Imamoglu, Atac and Schmidt, Richard},
  journal = {Phys. Rev. Lett.},
  volume = {133},
  issue = {22},
  pages = {226903},
  numpages = {9},
  year = {2024},
  month = {Nov},
  publisher = {American Physical Society},
  doi = {10.1103/PhysRevLett.133.226903},
  url = {https://link.aps.org/doi/10.1103/PhysRevLett.133.226903}
}

@article{morales2026non,
  title={Non-uniform quantum geometry stabilizes generalized {Wigner} crystals},
  author={Morales-Dur{\'a}n, Nicol{\'a}s and Wolf, Tobias MR and Shi, Jingtian and Soejima, Tomohiro and Millis, Andrew J and Cano, Jennifer},
  journal={arXiv preprint arXiv:2609.04149},
  year={2026}
}

@article{valenti2025quantum,
  title={Quantum geometry driven crystallization: A neural-network variational {Monte Carlo} study},
  author={Valenti, Agnes and Vituri, Yaar and Yang, Yubo and Parker, Daniel E and Soejima, Tomohiro and Dong, Junkai and Morales, Miguel A and Vishwanath, Ashvin and Berg, Erez and Zhang, Shiwei},
  journal={arXiv preprint arXiv:2512.07947},
  year={2025}
}

@article{tan2024parent,
  title={Parent {Berry} curvature and the ideal anomalous {Hall} crystal},
  author={Tan, Tixuan and Devakul, Trithep},
  journal={Physical Review X},
  volume={14},
  number={4},
  pages={041040},
  year={2024},
  publisher={APS}
}

@article{bernevig2026berry,
  title = {Berry trash can: A model of interacting electrons in rhombohedral graphene},
  author = {Bernevig, B. Andrei and Kwan, Yves H.},
  journal = {Phys. Rev. B},
  volume = {114},
  issue = {24},
  pages = {245134},
  numpages = {90},
  year = {2026},
  month = {Oct},
  publisher = {American Physical Society},
  doi = {10.1103/txcg-ss55},
  url = {https://link.aps.org/doi/10.1103/txcg-ss55}
}

@article{PhysRevB.84.115115,
  title = {Hartree-Fock phase diagram of the two-dimensional electron gas},
  author = {Bernu, B. and Delyon, F. and Holzmann, M. and Baguet, L.},
  journal = {Phys. Rev. B},
  volume = {84},
  issue = {11},
  pages = {115115},
  numpages = {7},
  year = {2011},
  month = {Sep},
  publisher = {American Physical Society},
  doi = {10.1103/PhysRevB.84.115115},
  url = {https://link.aps.org/doi/10.1103/PhysRevB.84.115115}
}

\onecolumngrid
\section*{End Matter}

\twocolumngrid

{\em $\lambda$-jellium model and effective interaction---}\label{app_sec_model} 
The single-particle Hamiltonian of the spinless $\lambda$-jellium model is given by \cite{soejima2025lambda}
\begin{align}
    h_{0}(\nabla) = \Delta \left(
        \begin{array} {cc}
            -\lambda^2 \nabla^2 & \i\lambda \partial_{z} \\
            \i\lambda \overline{\partial}_{z} & 1
	\end{array}
        \right) + \frac{1}{r_{s}^2}\left(\frac{1}{\i}\nabla\right)^{2},
\end{align}
where $\partial_z=\partial_x-\i\partial_y$ and $\overline{\partial}_z = \partial_x+\i\partial_y$. We use dimensionless units such that the Hamiltonian, $h_0$, the coordinates, and the parameters $\lambda$ and $r_s$, as well as the gradient operator $\nabla$, are all dimensionless.

The corresponding spinful Hamiltonian is defined as
\begin{align}
    H_{0} = \left(
        \begin{array} {cc}
            h_{0}(\nabla) &  \\
            & h_{0}^{*}(\nabla)
	\end{array}
        \right),
\end{align}
where the two blocks correspond to time-reversal-related spin sectors. The eigenstates are written as
\begin{equation}
\psi_{\bm{k},n}(\bm{r})=\chi_{\bm{k}}^n
\e^{\i\bm{k}\cdot\bm{r}},
\end{equation}
where the four-component spinor $\chi_{\bm{k}}^n$ satisfies
\begin{equation}\label{app_eq_eignvec}
H_0(\bm{k})\chi_{\bm{k}}^n = \epsilon_{\bm{k},n}\chi_{\bm{k}}^n,
\end{equation}
for $\e^{-\i\bm{k}\cdot\bm{r}}H_{0}\e^{\i\bm{k}\cdot\bm{r}}=H_{0}(\bm{k})$.
Here, $n$ denotes the combined band and spin index.

We denote the creation and annihilation operators in the original orbital basis by $d_{\bm{k},\mu}^{\dagger}$ and $d_{\bm{k},\mu}$, respectively, and those in the band basis by $c_{\bm{k},n}^{\dagger}$ and $c_{\bm{k},n}$. Here, $\mu$ labels the combined orbital and spin degrees of freedom. The density operator can then be written as
\begin{equation}
    \rho_{\bm{q}}=\sum_{\bm{k}}\sum_{\mu} d_{\bm{k},\mu}^{\dagger}d_{\bm{k}+\bm{q},\mu} = \sum_{\bm{k}}\sum_{n,m}\left[\Lambda_{\bm{k},\bm{k}+\bm{q}}\right]_{nm} c_{\bm{k},n}^{\dagger}c_{\bm{k}+\bm{q},m},
\end{equation}
where we have defined the form factor
\begin{equation}    \left[\Lambda_{\bm{k},\bm{k}+\bm{q}}\right]_{nm}=\sum_{\mu}\left(\chi_{\bm{k},\mu}^{n}\right)^{*}\chi_{\bm{k}+\bm{q},\mu}^{m}\equiv \braket{\chi_{\bm{k}}^n|\chi_{\bm{k}+\bm{q}}^m}.
\end{equation}

The Coulomb interaction written in the band basis is
\begin{align}
H_{el-el} =&\frac{1}{A_{s}} \sum_{\bm{q}}\sum_{\bm{k},\bm{k'}}\sum_{n,m,n',m'} V(\bm{q})\nn\\
&\times\left[\Lambda_{\bm{k},\bm{k}+\bm{q}}\right]_{nm} \left[\Lambda_{\bm{k'},\bm{k'}-\bm{q}}\right]_{n'm'} \nn\\
&\times c_{\bm{k},n}^{\dagger} c_{\bm{k'},n'}^{\dagger} c_{\bm{k'}-\bm{q},m'} c_{\bm{k}+\bm{q},m},
\end{align}
where $V(\bm{q})=2\pi/|\bm{q}|$ is the unscreened Coulomb interaction and $A_s$ is the total system area. The $\mathbf q=0$ component of the Coulomb interaction is canceled by the uniform neutralizing background and is therefore omitted. 

We now consider the Holstein model for electron-phonon coupling, with a single Einstein optical phonon mode, $\omega_{\bm{q}}=\omega_{\rm OP}$, and a momentum-independent local coupling, $g_{\bm{q}}(\bm{k})=g$. The electron-phonon coupling is
\begin{equation}
H_{\rm EPC} = \frac{1}{\sqrt{A_s}} \sum_{\bm{q}} g\,\rho_{\bm{q}} \left( a_{-\bm{q}} + a_{\bm{q}}^{\dagger}\right),
\end{equation}
where $a_{\bm{q}}$ is the phonon annihilation operator.
Integrating out the phonon degrees of freedom generates a phonon-mediated electron-electron interaction. Because the optical-phonon energy is assumed to be much larger than the relevant electronic energy scale, $\epsilon_{\bm{k},n}\ll\hbar\omega_{\rm OP}$, the interaction can be approximated by its leading static contribution,
\begin{align}
    \frac{1}{r_s}H_{el-el}^{ph} = &-\frac{r_{g}}{r_{s}A_{s}}\sum_{\bm{k},\bm{k'}}\sum_{\bm{q}} \sum_{n,m,n',m'} \nn\\
&\times\left[\Lambda_{\bm{k},\bm{k}+\bm{q}}\right]_{nm}\left[\Lambda_{\bm{k'},\bm{k'}-\bm{q}}\right]_{n'm'} \nn\\
&\times c_{\bm{k},n}^{\dagger} c_{\bm{k'},n'}^{\dagger} c_{\bm{k'}-\bm{q},m'} c_{\bm{k}+\bm{q},m},
\end{align}
where
\begin{equation}
\frac{r_{g}}{r_{s}}=\frac{g^2}{\hbar\omega_{\rm OP}}.
\end{equation}

Finally, projecting onto the lowest band gives
\begin{align}
    H = &\sum_{\bm{k},\sigma=\uparrow,\downarrow}\frac{1}{r_{s}^2}|\bm{k}|^{2}c_{\bm{k},\sigma}^{\dagger}c_{\bm{k},\sigma}+ \frac{1}{r_s}\left(H_{el-el} + H_{el-el}^{ph} \right),
\end{align}
where $c_{\bm{k},\sigma}$ now denotes the annihilation operator for an electron in the lowest band with spin $\sigma$ and
\begin{align}
\label{eq:Hint}
    H_{el-el} + H_{el-el}^{ph}=&\frac{1}{A_{s}} \sum_{\bm{q}}\sum_{\bm{k},\bm{k'}}\sum_{\sigma, \sigma'=\uparrow,\downarrow} v(\bm{q})\nn\\
&\times\left[\Lambda_{\bm{k},\bm{k}+\bm{q}}\right]_{\sigma\sigma} \left[\Lambda_{\bm{k'},\bm{k'}-\bm{q}}\right]_{\sigma'\sigma'} \nn\\
&\times c_{\bm{k},\sigma}^{\dagger} c_{\bm{k'},\sigma'}^{\dagger} c_{\bm{k'}-\bm{q},\sigma'} c_{\bm{k}+\bm{q},\sigma},
\end{align}
with $v(\bm q) =V(\bm{q})-r_{g}$.
Since we have projected to the lowest band, the band index on the form factor is replaced by only a spin index,
$\left[\Lambda_{\bm{k},\bm{k}+\bm{q}}\right]_{\sigma\sigma}=\langle\chi_{\bm{k},\sigma}|\chi_{\bm{k}+\bm{q},\sigma}\rangle$.

{\em Wigner crystal superlattice---}\label{app_sec_superlattice} 
We allow for spontaneous translation symmetry breaking driven by electron-electron interactions. We consider a triangular Wigner-crystal lattice with primitive vectors
\begin{equation}\label{app_eq_lattice_def}
\bm{a}_1=L(1,0),
\qquad
\bm{a}_2=L(1/2,\sqrt{3}/2),
\end{equation}
and corresponding reciprocal lattice vectors
\begin{equation} \label{app_eq_reciprocal_lattice_def}
\bm{g}_{1}
=
\frac{2\pi}{L}
\left(1,-\frac{1}{\sqrt{3}}\right),
\qquad
\bm{g}_{2}
=
\frac{2\pi}{L}
\left(0,\frac{2}{\sqrt{3}}\right),
\end{equation}
and $\bm{g}_{3}=-\bm{g}_{1}-\bm{g}_{2}$.
The lattice constant
$L=a\sqrt{2\pi/\sqrt{3}}$
is chosen such that the electron density is $\rho=1/(\pi a^2)$. We use $a=1$ as the unit of length. The area of the Wigner-crystal unit cell is therefore
\begin{equation}
A_{\rm UC}=\frac{\sqrt{3}}{2}L^2=\pi a^2,
\end{equation}
and the total system area is $A_s=N_{e}A_{\rm UC}$, where $N_e$ is the number of electrons. This construction corresponds to one electron per Wigner-crystal unit cell. For the spin-unpolarized state, which contains two electrons per unit cell, we instead take $L\rightarrow\sqrt{2}L$ so that the electron density remains fixed.

\appendix
\onecolumngrid

\renewcommand{\appendixname}{Supplemental Material}

\makeatletter
\c@secnumdepth=4 
\makeatother

\setcounter{section}{0}

\renewcommand{\thesection}{\Alph{section}}

\setcounter{figure}{0}
\renewcommand{\thefigure}{S\arabic{figure}}

\newpage
\section{Band Folding Basis and Hartree-Fock Calculation}
\label{sec:HF}

The Wigner-crystal superlattice defines a reduced Brillouin zone (BZ) into which the original dispersion is folded. The kinetic term can therefore be rewritten as
\begin{equation}
    \sum_{\bm{k},\sigma}\epsilon_{\bm{k}}c_{\bm{k},\sigma}^{\dagger}c_{\bm{k},\sigma}=\sum_{\bm{k}\in\rm{BZ}}\sum_{\bm{g}}\sum_{\sigma}\epsilon_{\bm{k}+\bm{g}}c_{\bm{k}+\bm{g},\sigma}^{\dagger}c_{\bm{k}+\bm{g},\sigma}=\sum_{\bm{k}\in\rm{BZ}}\sum_{\alpha}\sum_{\sigma}\epsilon_{\bm{k},\alpha}c_{\bm{k},\alpha,\sigma}^{\dagger}c_{\bm{k},\alpha,\sigma},
\end{equation}
where $\bm{g}=n_1 \bm{g}_{1}+n_2 \bm{g}_{2}$ with integer $n_{1,2}$,
and each $\bm{g}$ corresponds to a distinct folded-band index $\alpha$.
We define the form factor in this basis
\begin{equation}
\left[\mathcal{F}_{\bm{q}}(\bm{k})\right]_{\alpha,\sigma;\beta,\sigma'} = \langle \phi_{[\bm{k}],\alpha,\sigma}|\phi_{[\bm{k} + \bm{q}],\beta,\sigma'} \rangle ~\delta_{[\bm{k}]+\bm{g}_\alpha , [\bm{k}+\bm{q}]+\bm{g}_\beta},
\end{equation}
where $\lvert\phi_{[\bm k],\alpha,\sigma}\rangle$ denotes an eigenstate of the folded-band Hamiltonian;
$[\bm{k}]$ denotes the momentum $\bm{k}$ shifted by a reciprocal lattice vector into the first BZ; $\delta_{\bm{k},\bm{k}'}$ is a Kronecker delta function; and $\bm{g}_\alpha$ denotes the reciprocal lattice vector $\bm{g}$ corresponding to the folded-band index $\alpha$.

The interaction Hamiltonian can be expressed as
\begin{align}\label{app_eq_eff_int}
H_{el-el}+H_{el-el}^{ph}
=&\frac{1}{A_{s}} \sum_{\bm{q}}\sum_{\bm{k},\bm{k'}\in\rm{BZ}}\sum_{\alpha,\beta,\gamma,\delta}\sum_{ \sigma,\sigma'=\uparrow,\downarrow} v(\bm{q}) \nn \\
&~~~~~\left[\mathcal{F}_{\bm{q}}(\bm{k})\right]_{\alpha,\sigma;\delta,\sigma}\left[\mathcal{F}_{-\bm{q}}(\bm{k'})\right]_{\beta,\sigma';\gamma,\sigma'} c_{\bm{k},\alpha,\sigma}^{\dagger} c_{\bm{k'},\beta,\sigma'}^{\dagger} c_{[\bm{k'}-\bm{q}],\gamma,\sigma'} c_{[\bm{k}+\bm{q}],\delta,\sigma}.
\end{align}

We solve the interacting Hamiltonian self-consistently within the HF approximation, following Refs.~\cite{soejima2025lambda}. Introducing the density matrix
\begin{equation}
\left[P_{\bm{k}}\right]_{\beta\sigma';\alpha,\sigma}=\braket{c_{\bm{k},\alpha,\sigma}^{\dagger}c_{\bm{k},\beta,\sigma'}},
\end{equation}
the HF Hamiltonian is written as
\begin{equation}
H_{\rm HF}
=
H_{\rm kin}+H_H+H_F,
\label{app_eq_hff_total}
\end{equation}
where
\begin{equation}
H_{\rm kin}
=
\sum_{\bm{k}\in{\rm BZ}}
\sum_{\alpha,\sigma}
\epsilon_{\bm{k},\alpha}
c_{\bm{k},\alpha,\sigma}^{\dagger}
c_{\bm{k},\alpha,\sigma},
\end{equation}
and
\begin{align}
    H_{H} = \frac{2}{r_{s}A_s}\sum_{\bm{k}\in\rm{BZ}} \bm{c}_{\bm{k}}^{\dagger}\left[\sum_{\bm{g}}v(\bm q)\mathcal{F}_{\bm{g}}(\bm{k}) \mathrm{tr}\left[P_{\bm{k'}} \mathcal{F}_{\bm{g}}(\bm{k'})^{\dagger}\right]\right]\bm{c}_{\bm{k}}, \\
    H_{F} = -\frac{2}{r_{s}A_s}\sum_{\bm{k}\in\rm{BZ}} \bm{c}_{\bm{k}}^{\dagger}\left[\sum_{\bm{q}}v(\bm q)\mathcal{F}_{\bm{q}}(\bm{k})P_{[\bm{k}+\bm{q}]} \mathcal{F}_{\bm{q}}(\bm{k})^{\dagger}\right]\bm{c}_{\bm{k}},
\end{align}
where $\mathrm{tr}[A_{\bm{k}}]=\sum_{\bm{k}\in\rm{BZ}}\sum_{\alpha}\sum_{\sigma} \left[A_{\bm{k}}\right]_{\alpha,\sigma;\alpha,\sigma}$ and spin and band indices are suppressed, i.e, $\bm{c}_{\bm{k}}^{\dagger}=(c_{\bm{k},\alpha=1,\sigma=\uparrow}^{\dagger}, c_{\bm{k},\alpha=2,\sigma=\uparrow}^{\dagger},\cdots, c_{\bm{k},\alpha=1,\sigma=\downarrow}^{\dagger},\cdots )$.

The total energy per electron is calculated as
\begin{equation}\label{app_eq:total_energy}
\epsilon_{\rm tot}
=
\frac{1}{2N_e}
\langle 
2H_{\rm kin}+H_H+H_F
\rangle.
\end{equation}

For the numerical calculations, we use a $N_1\times N_2=12\times12$ momentum mesh, and take the reciprocal lattice vectors $\bm{g}$ satisfying $|\bm{g}| \leq 4|\bm{g}_1|$ as the continuum basis. For the spin-polarized state, we consider one electron per Wigner-crystal unit cell $A_{UC}$ and fill the single folded band. For the spin-unpolarized state, we consider two electrons per larger unit cell $2A_{UC}$ and fill one folded band for each spin. The Wigner-crystal unit-cell area is adjusted accordingly so that the two calculations correspond to the same electron density. We compare their energies using the energy per electron in Eq.~\eqref{app_eq:total_energy}. 
(We do not include the $\bm{q}=0$ term in the self-consistent HF calculations because it is canceled by the background charge at charge neutrality.) To obtain the phase diagrams, we performed five self-consistent HF calculations with different random initial density matrices at each parameter point.

\section{Bethe-Salpeter equation and stability of ferromagnetism}
\label{sec:BS}

We determine the stability of the fully spin-polarized state by solving the
spin-flip Bethe--Salpeter equation (BSE) for the projected Hamiltonian in
Eq.~(13). We take
\begin{equation}
|\mathrm{FM}\rangle
=
\prod_{\mathbf{k}\in{\rm occ}}
c^\dagger_{\mathbf{k},\uparrow}|0\rangle,
\qquad
k_{F,1}=\sqrt{4\pi\rho}=2.
\end{equation}
Here, \(k_{F,1}\) is the Fermi wave vector of the homogeneous, fully spin-polarized, reference state, consistent with the conventions in the main text, and ``occ'' denotes the occupied spin-up momentum disk, \( |\mathbf{k}|<k_{F,1} \). 
We consider a general spin-flip particle-hole excitation with momentum $\mathbf{Q}$, parameterized by the coefficients $\phi_{\mathbf{Q}}(\mathbf{k})$,
\begin{equation}
|\Psi_{\mathbf{Q}}\rangle
=
\sum_{\mathbf{k}\in{\rm occ}}
\phi_{\mathbf{Q}}(\mathbf{k})
c_{\mathbf{k}+\mathbf{Q},\downarrow}^{\dagger}
c_{\mathbf{k},\uparrow}
|\mathrm{FM}\rangle .
\end{equation}

The BSE takes the form
\begin{align}
E_{\mathbf{Q}}\phi_{\mathbf{Q}}(\mathbf{k})
={}&
\left[
\epsilon_{\mathbf{k}+\mathbf{Q}}
-\epsilon_{\mathbf{k}}
+\Sigma_{\rm ex}(\mathbf{k})
\right]
\phi_{\mathbf{Q}}(\mathbf{k})
\nonumber\\
&-
\frac{2}{r_s}
\int_{\rm occ}\frac{d^2k'}{(2\pi)^2}
v(|\mathbf{k}-\mathbf{k}'|)
[\Lambda_{\mathbf{k}',\mathbf{k}}]_{\uparrow\uparrow}
[\Lambda_{\mathbf{k}+\mathbf{Q},
\mathbf{k}'+\mathbf{Q}}]_{\downarrow\downarrow}
\phi_{\mathbf{Q}}(\mathbf{k}'),
\end{align}
where
\begin{equation}
\Sigma_{\rm ex}(\mathbf{k})
=
\frac{2}{r_s}
\int_{\rm occ}\frac{d^2p}{(2\pi)^2}
v(|\mathbf{k}-\mathbf{p}|)
\left|
[\Lambda_{\mathbf{k},\mathbf{p}}]_{\uparrow\uparrow}
\right|^2 ,
\end{equation}
and $\epsilon_{\mathbf{k}}=|\mathbf{k}|^2/r_s^2$. 
The Hartree contribution
cancels for the neutral spin-flip excitation.

\begin{figure}
    \centering
    \includegraphics[width=0.6\textwidth]{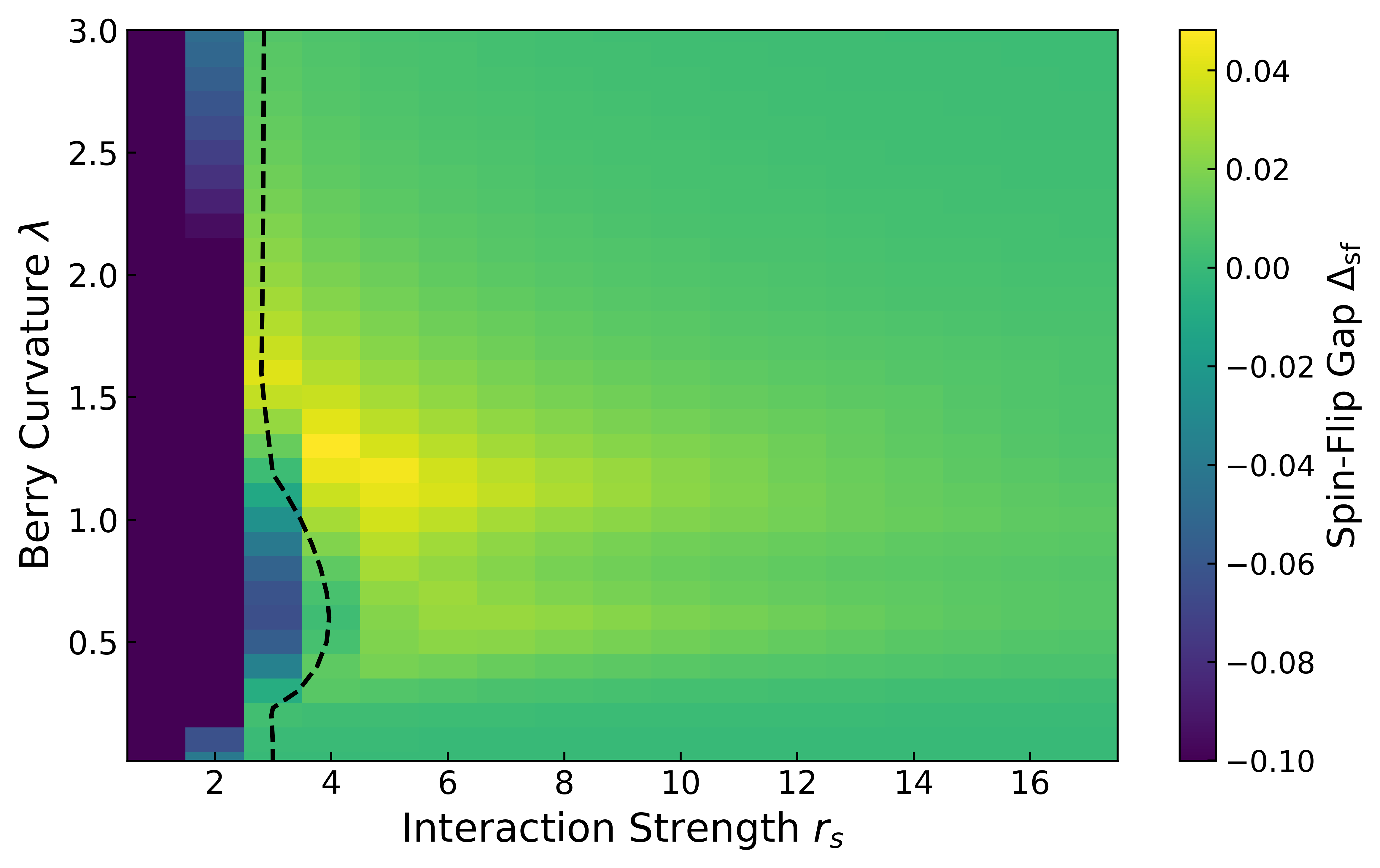}
    \caption{Spin-flip gap in the $(r_s, \lambda)$ parameter space. Black dash line indicates $\Delta_{\rm sf}=0$.}
    \label{app_fig_sf_gap}
\end{figure}

We discretize the occupied momentum disk and diagonalize the BSE for
$\mathbf{Q}=(Q_x,0)$. The spin-flip gap is
\begin{equation}
\Delta_{\rm sf}
=
\min_{Q_x}E_0(Q_x),
\end{equation}
where $E_0(Q_x)$ is the lowest BSE eigenvalue. The condition
$\Delta_{\rm sf}=0$ defines the spin-flip instability boundary, shown in
Fig.~\ref{fig:phasediagram}. Figure~\ref{app_fig_sf_gap} shows the spin-flip gap as a function of $r_s$ and $\lambda$.

\section{Estimating critical $\lambda$ from Berry-curvature criterion}\label{app_sec_criterion}

The critical value of $\lambda$ for the onset of the anomalous Hall crystal can be estimated by the condition that the Berry curvature integrated over the crystalline Brillouin zone reaches $\pi$, i.e., $\int_{\rm{BZ}}d^2k\,\Omega(\bm{k})=\pi$~\cite{soejima2024anomalous,dong2024stability,crepel2025efficient,soejima2025lambda}. 
In this section, we derive this value of $\lambda$ for both spin-polarized and spin-unpolarized crystals, extending the analysis of the spinless case in Ref.~\cite{soejima2025lambda}, and compare to the fully self-consistent HF calculation.

For the $\lambda$-jellium model, the Berry curvature is given by
\begin{equation}
    \Omega(\lambda,\bm{k})=2\left(\frac{\lambda}{1+\lambda^2|\bm{k}|^2}\right)^2.
\end{equation}
Integrating over a disk of radius $k_{F,\nu}$, with $\nu=1$ and $2$ corresponding to spin-polarized and spin-unpolarized states, respectively, we obtain
\begin{equation}
    I(\lambda,k_{F,\nu})=\int_{|\bm{k}|\leq k_{F,\nu}}d^2k\,\Omega(\lambda,\bm{k})=2\pi\frac{\lambda^2 k_{F,\nu}^2}{1+\lambda^2 k_{F,\nu}^2}.
\end{equation}
Applying the Berry-curvature criterion $I(\lambda^{C,\nu},k_{F,\nu})=\pi$ yields
\begin{equation}
    \lambda^{C,\nu}=\frac{1}{k_{F,\nu}}=\sqrt{\frac{\nu}{4\pi\rho}}.
\end{equation}
Using $\rho=1/(\pi a^2)$ and setting $a=1$, we obtain
\begin{equation}
    \lambda^{C,\nu}=
    \begin{cases}
        1/2, & \nu=1,\\
        1/\sqrt{2}\simeq0.71, & \nu=2.
    \end{cases}
\end{equation}
Fig.~\ref{fig:phasediagram} in the main text shows that these estimates are in good agreement with the phase boundaries obtained from the full HF calculations.

\section{Robustness of \(\mathbb{Z}_2\) crystal against spin-mixing in the density matrix} \label{app_sec_spin_mixing}

To obtain the phase diagrams in the main text, we imposed spin conservation in the HF density matrix.
In Fig.~\ref{fig:phononphasediagram}, where we expect spin-unpolarized phases, we further enforced equal spin fillings, $\nu_{\uparrow}=\nu_{\downarrow}=1$. To examine the robustness of the $\mathbb{Z}_2$ crystal against 
spin-mixing in the density matrix,
we also performed fully unrestricted HF calculations at $\lambda=1.5$ and $r_g=3$.

\begin{figure}
    \centering
    \includegraphics[width=0.6\textwidth]{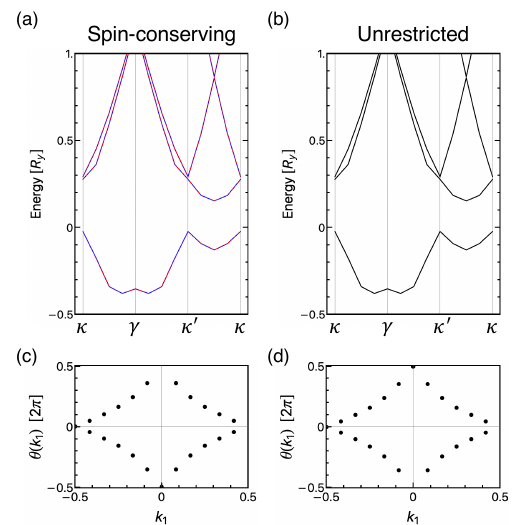}
    \caption{Comparison of spin-conserving and unrestricted HF calculations. (a,b) HF band structures and (c,d) Wilson-loop spectra of the lowest two bands, obtained from (a,c) spin-conserving and (b,d) unrestricted HF calculations. In (a), dashed red and solid blue lines represent the spin-up and spin-down bands, respectively, while in (b), all bands are doubly degenerate.}
    \label{app_fig_check_spin_mixing}
\end{figure}

Figure~\ref{app_fig_check_spin_mixing} compares the HF band structures and Wilson-loop spectra obtained from the spin-conserving and unrestricted HF calculations. Both calculations yield nearly identical band structures and the same nontrivial $\mathbb{Z}_2$ invariant, demonstrating the robustness of the $\mathbb{Z}_2$ crystal against spin mixing in the density matrix.

The Wilson-loop spectra were calculated following Ref.~\cite{PhysRevB.84.075119}. We parameterize the crystal momentum as $\bm{k}=k_1\bm{g}_1+k_2\bm{g}_2$, where $\bm{g}_1$ and $\bm{g}_2$ are the reciprocal lattice vectors for spin-unpolarized states and $k_1,k_2\in\mathbb{R}$. The Wilson-loop phases $\theta_n(k_1)$ are obtained by integrating along the $k_2$ direction at fixed $k_1$.

We also examined the stability of the other spin-unpolarized crystalline phases against spin mixing in the density matrix. At $\lambda=0$, both the AFM WC (previously reported in Ref.~\cite{PhysRevB.84.115115}) and TRS WC remain stable in unrestricted HF calculations, consistent with the SU(2) spin-rotation symmetry of the model. At larger $\lambda$, however, in-plane magnetic ordering can emerge, and the spin-resolved Chern numbers are no longer well-defined. In particular, at $\lambda=1.5$ and $r_g=0$, we find that an antiferromagnetic crystal with in-plane magnetic order has a lower total energy than the AFM SHC.

Since allowing spin mixing in the HF density matrix can further lower the energy of spin-unpolarized crystals, relaxing the spin-conservation constraint may shift the phase boundary between spin-polarized and spin-unpolarized crystals toward larger $r_s$. A systematic determination of the unrestricted HF phase diagram is left for future work.

\section{Spin-polarization diagnostic of time-reversal-symmetry}\label{app_sec_spin_polarization}

\begin{figure}
    \centering
    \includegraphics[width=0.6\textwidth]{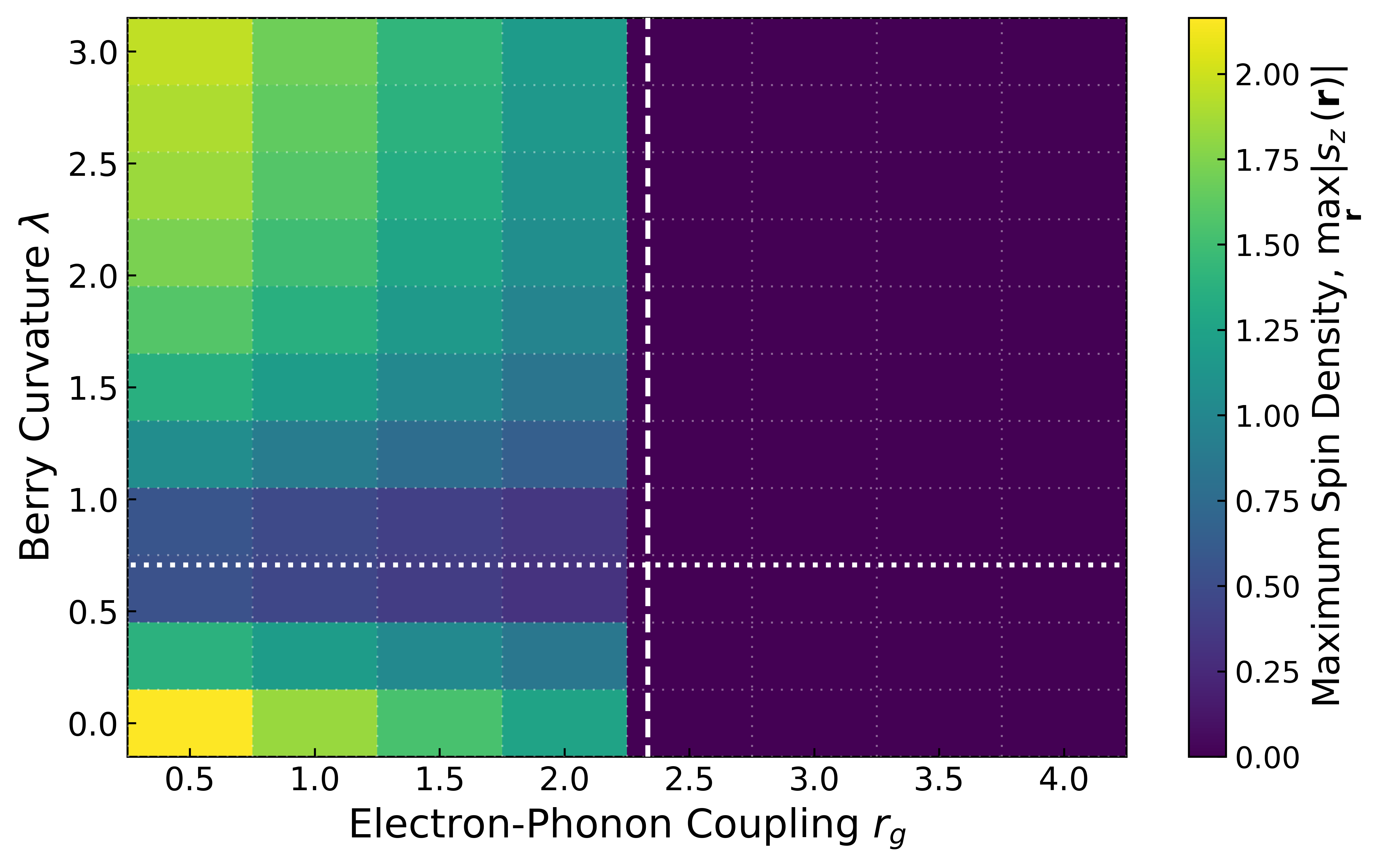}
    \caption{Maximum value of the real-space spin distribution, $\max_{\bm{r}}[s_z(\bm{r})]$, in the $(r_g,\lambda)$ parameter space spanned by Fig.~\ref{fig:phononphasediagram}(a). The white vertical dashed line indicates the critical electron-phonon coupling $r_g^C$ estimated from the perturbative model introduced in Appendix~\ref{app_sec_hsp_model}, while the white horizontal dotted line indicates the critical value $\lambda^{C,\nu=2}$ for the topological transition between spin-unpolarized states, determined by the Berry-curvature criterion (derivation in SM~\ref{app_sec_criterion}).}
    \label{app_fig_spin_density}
\end{figure}

In this section, we confirm that the time-reversal-symmetry (TRS)-preserving states reported in Fig.~\ref{fig:phononphasediagram}(a) have vanishing real-space spin distribution, $s_{z}(\bm{r})$, defined in the main text.
Specifically, Fig.~\ref{app_fig_spin_density} shows the maximum value of $s_{z}(\bm{r})$ at each point in the $(r_g,\lambda)$ parameter space, corresponding to the same parameter region as Fig.~\ref{fig:phononphasediagram}(a). For $r_g$ above the critical value $r_g^C$, indicated by the vertical dashed line, the spin distribution vanishes, consistent with a TRS-preserving state. In contrast, a finite spin distribution appears for $r_g<r_g^C$, indicating TRS breaking. 

\section{Perturbative Symmetry-Indicator Approach}\label{app_sec_hsp_model}

In the main text, our fully self-consistent HF calculations reveal the emergence of the $\mathbb{Z}_2$ crystal phase with increasing electron-phonon coupling. 
To gain analytical insight into these transitions and provide a computationally inexpensive symmetry-based prediction of the HF phase boundaries, we introduce a 
perturbative model that amounts to a single-shot HF calculation within each symmetry sector and includes only the high-symmetry momenta, following Ref.~\cite{crepel2025efficient,soejima2024anomalous}.
The justification is that for a relatively weak HF potential, the band structure remains unchanged except near the high-symmetry points. We then identify the lowest-energy symmetry sector and use its symmetry eigenvalues to determine the topological invariants.

We start from the unfolded Hamiltonian projected onto the lower band from Eq.~\ref{eq:Hint}, 
\begin{align}\label{app_eq_proj_holstein_jellium}
    H&=\sum_{\bm{k}}\sum_{\sigma} \frac{1}{r_s^2}|\bm{k}|^{2} c^{\dagger}_{\bm{k},\sigma}c_{\bm{k},\sigma} +\frac{1}{r_{s}A_{s}} \sum_{\bm{q}}\sum_{\bm{k},\bm{k'}}\sum_{\sigma, \sigma'=\uparrow,\downarrow} v(\bm{q}) \Lambda_{\bm{k},\bm{k}+\bm{q}}^\sigma \Lambda_{\bm{k'},\bm{k'}-\bm{q}}^{\sigma'}c_{\bm{k},\sigma}^{\dagger} c_{\bm{k'},\sigma'}^{\dagger} c_{\bm{k'}-\bm{q},\sigma'} c_{\bm{k}+\bm{q},\sigma},
\end{align}
where we define the effective interaction $v(\bm{q})=2\pi/|\bm{q}|-r_{g}$ and the simplified notation $\Lambda_{\bm{k},\bm{k}+\bm{g}}^{\sigma}=\left[\Lambda_{\bm{k},\bm{k}+\bm{g}}\right]_{\sigma\sigma}$. 
In this section, we restrict our analysis to a spin-unpolarized state. Accordingly, the unit cell  lattice vectors are $\sqrt{2}$ times larger than those of the spin-polarized state. For notational simplicity, we continue to denote the corresponding lattice and reciprocal lattice vectors by $\bm{L}_j$ and $\bm{g}_j$, respectively, and the high-symmetry point by $\gamma$, $\kappa$, and $\kappa'$.
Within the HF approximation, we obtain the HF Hamiltonian 
\begin{align}\label{app_eq_hf_ham}
    H_{\rm{HF}}=\sum_{\bm{k}}\sum_{\sigma} \frac{1}{r_s^2}|\bm{k}|^{2} c^{\dagger}_{\bm{k},\sigma}c_{\bm{k},\sigma} + \frac{2}{r_{s}A_{s}}\sum_{\bm{g}}\sum_{\bm{k}}\sum_{\sigma} V_{\bm{k},\bm{g},\sigma}^{\rm{HF}} \Lambda_{\bm{k},\bm{k}+\bm{g}}^{\sigma} c_{\bm{k},\sigma}^{\dagger}c_{\bm{k}+\bm{g},\sigma},
\end{align}
where $V_{\bm{k},\bm{g},\sigma}^{\rm{HF}} = V_{\bm{g}}^{\rm{H}} - V_{\bm{k},\bm{g},\sigma}^{\rm{F}}$ with 
\begin{align}
    V_{\bm{g}}^{\rm{H}} &= \sum_{\bm{k'}}\sum_{\sigma'} v(\bm{g}) \rho_{\bm{k'},-\bm{g}}^{\sigma'}, \\    V_{\bm{k},\bm{g},\sigma}^{\rm{F}} &= \sum_{\bm{k'}} v(\bm{k'}-\bm{k}-\bm{g})\frac{\Lambda_{\bm{k},\bm{k'}-\bm{g}}^{\sigma}\Lambda_{\bm{k'},\bm{k}+\bm{g}}^{\sigma}}{\Lambda_{\bm{k'},\bm{k'}-\bm{g}}^{\sigma}\Lambda_{\bm{k},\bm{k}+\bm{g}}^{\sigma}}\rho_{\bm{k'},-\bm{g}}^{\sigma}.\label{app_eq_Fock_potential}
\end{align}
Here, we have removed the constant term arising from the HF approximation.
The density operator is defined by the expectation value $\rho_{\bm{k},\bm{g}}^{\sigma}\equiv\Lambda_{\bm{k},\bm{k}+\bm{g}}^{\sigma}\braket{c^{\dagger}_{\bm{k},\sigma}c_{\bm{k}+\bm{g},\sigma}}$, where we have assumed spin conservation,
$\braket{c^{\dagger}_{\bm{k},\sigma}c_{\bm{k}+\bm{q},\sigma'}}= \delta_{\sigma,\sigma'}\sum_{\bm{g}}\delta_{\bm{q},\bm{g}}\braket{c^{\dagger}_{\bm{k},\sigma}c_{\bm{k}+\bm{g},\sigma}}$. 
Eq.~\ref{app_eq_hf_ham} is mathematically equivalent to Eq.~\ref{app_eq_hff_total}, but written in a different basis: the former uses momenta folded into the superlattice BZ, while the latter is written in the original momentum basis following the notation of Ref.~\cite{crepel2025efficient}.

The total energy is given as 
\begin{align}\label{app_eq_HF_energy}
    E_{tot}=\sum_{\bm{k}}\sum_{\sigma} \frac{1}{r_s^2}|\bm{k}|^{2} \rho_{\bm{k},\bm{0}}^{\sigma} + \frac{1}{r_{s}A_{s}}\sum_{\bm{g}}\sum_{\bm{k}}\sum_{\sigma} V_{\bm{k},\bm{g},\sigma}^{\rm{HF}} \rho_{\bm{k},\bm{g}}^{\sigma}.
\end{align}

We now make several approximations.
We assume that the HF ground state preserves $C_{3z}$ symmetry and that the BZ is hexagonal.
We then apply the resonant approximation \cite{crepel2025efficient} and thus from here on only consider the high-symmetry points $\gamma, \kappa, ~\text{and}~\kappa'$. 
Finally, we only retain the first harmonic terms, i.e., the $\bm{g}$ of smallest magnitude.
With our band projection, the kinetic term becomes a constant. We decompose the Coulomb term as
\begin{align}\label{app_eq_total_coulomb}
    E_{tot}^{\rm{C}} &=  \frac{1}{r_{s}A_{s}}\sum_{\bm{g}}\sum_{\bm{k}}\sum_{\sigma} V_{\bm{k},\bm{g},\sigma}^{\rm{HF}} \rho_{\bm{k},\bm{g}}^{\sigma} \nn\\
    & = \sum_{\sigma} E_{\sigma}^{\rm{C}} + E_{\uparrow\downarrow}.
\end{align}
The first term is the total Coulomb energy for each spin sector, which was derived in previous work on anomalous Hall crystals in spin-polarized systems~\cite{soejima2024anomalous},
\begin{align} \label{app_eq_spin_coulomb}
    E_{\sigma}^{\rm{C}} &=  \frac{1}{r_{s}A_{s}}\sum_{\bm{g}}\sum_{\bm{k},\bm{k'}} \left[v(\bm{g})-v(\bm{k'}-\bm{k}-\bm{g})\frac{\Lambda_{\bm{k},\bm{k'}-\bm{g}}^{\sigma}\Lambda_{\bm{k'},\bm{k}+\bm{g}}^{\sigma}}{\Lambda_{\bm{k'},\bm{k'}-\bm{g}}^{\sigma}\Lambda_{\bm{k},\bm{k}+\bm{g}}^{\sigma}}\right] \rho_{\bm{k'},-\bm{g}}^{\sigma}\rho_{\bm{k},\bm{g}}^{\sigma},
\end{align}
and the second term is the total Coulomb energy between opposite spins, which only appears for spin-unpolarized crystals,
\begin{align} \label{app_eq_spin_mix}
    E_{\uparrow\downarrow} = \frac{2}{r_{s}A_{s}}\sum_{\bm{g}}\sum_{\bm{k},\bm{k'}} v(\bm{g})\rho_{\bm{k'},-\bm{g}}^{\uparrow}\rho_{\bm{k},\bm{g}}^{\downarrow}.
\end{align}

\begin{figure}
    \centering
    \includegraphics[width=0.2\textwidth]{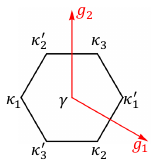}
    \caption{Superlattice Brillouin zone (BZ) and associated high symmetry points. Red arrows are the reciprocal lattice vectors.}
    \label{app_fig_hsp}
\end{figure}

We now derive the total energy as a function of the $C_{3z}$ eigenvalues at $\kappa$ and $\kappa'$.  
To do so, we construct $C_{3z}$-symmetric trial HF states at the high-symmetry points,
\begin{align}
\ket{\psi_{\gamma}^{\sigma}}&=\ket{\chi_{\bm{\gamma}}^{\sigma}}, \nn \\
\ket{\psi_{\kappa,\nu_{\kappa}^{\sigma}}^{\sigma}}&=\frac{1}{\sqrt{3}}\sum_{j=1}^{3}\omega^{-\nu_{\kappa}^{\sigma}(j-1)}\ket{\chi_{\bm{\kappa}_{j}}^{\sigma}}, \nn \\
\ket{\psi_{\kappa',\nu_{\kappa'}^{\sigma}}^{\sigma}}&=\frac{1}{\sqrt{3}}\sum_{j=1}^{3}\omega^{-\nu_{\kappa'}^{\sigma}(j-1)}\ket{\chi_{\bm{\kappa'}_{j}}^{\sigma}},
\label{app_eq_trialwfs}
\end{align}
where $\ket{\chi_{\bm{k}}^{\sigma}}$ is the spin-$\sigma$ eigenvector of the spinful $\lambda$-jellium model, defined in Eq.~\ref{app_eq_eignvec} of the \textit{End Matter}, and $\omega=\exp(i2\pi/3)$. The momenta $\bm{\kappa}_{j}$ and $\bm{\kappa'}_{j}$ are defined in Fig.~\ref{app_fig_hsp}. The integers $\nu_{\kappa}^{\sigma}$ and $\nu_{\kappa'}^{\sigma}$ label the $C_{3z}$ eigenvalues $\omega^{\nu_{\kappa}^{\sigma}}$ and $\omega^{\nu_{\kappa'}^{\sigma}}$ at the $\kappa$ and $\kappa'$ points, respectively. Different combinations of these eigenvalue indices characterize the competing HF states. The combinations corresponding to the antiferromagnetic Wigner crystal (AFM WC), antiferromagnetic spin Hall crystal (AFM SHC), time-reversal-symmetric Wigner crystal (TRS WC), and $\mathbb{Z}_2$ crystal ($\mathbb{Z}_2$C) states are summarized in Table~\ref{app_tab_hsp_state}.

We take a gauge satisfying the following equations for the $C_{3z}$, inversion $\mathcal{I}$, and time-reversal $\mathcal{T}$ operators,
\begin{align}
    C_{3z}\ket{\chi_{\bm{k}}^{\sigma}}=\exp^{\mp\i (\pi/3)}\ket{\chi_{R_{2\pi/3}\bm{k}}^{\sigma}}, ~~~~\mathcal{I}\ket{\chi_{\bm{k}}^{\sigma}}=\ket{\chi_{-\bm{k}}^{\sigma}}, ~~~~ \mathcal{T}\ket{\chi_{\bm{k}}^{\sigma}} = \pm\ket{\chi_{-\bm{k}}^{\overline{\sigma}}}.
\end{align}
$R_{\theta}$ is the two-dimensional rotation matrix, and the $\pm$ sign applies for $\sigma=\uparrow/\downarrow$;  $\overline{\sigma}$ denotes the opposite spin. The factor $\exp^{\mp\i (\pi/3)}$ originates from the spin-1/2 representation of the $C_{3z}$ rotation operator, where the $\mp$ correspond to spin-up and spin-down states, respectively.

\begin{table}[b]
    \centering
    \caption{For each phase in Fig.~\ref{fig:phononphasediagram}, we list the corresponding integers  $\nu^{\uparrow,\downarrow}_{\kappa,\kappa'}$, Chern number, and symmetries preserved. 
    The Chern number is given mod 3 by  $C_{3}^{\sigma}=\nu_{\kappa}^{\sigma}+\nu_{\kappa'}^{\sigma}$.
    Check marks indicate preserved symmetries.
    Other combinations of $\nu_{\kappa}^{\sigma}$ and $\nu_{\kappa'}^{\sigma}$ consistent with each phase correspond to different choices of the unit-cell center.}
    \label{tab:my_table}
    \begin{tabular}{c|cccc|cc|ccc}
        \hline
        Phase & $\nu_{\kappa}^{\uparrow}$ & $\nu_{\kappa'}^{\uparrow}$ & $\nu_{\kappa}^{\downarrow}$ & $\nu_{\kappa'}^{\downarrow}$ & $C_{3}^{\uparrow}$ & $C_{3}^{\downarrow}$ & $\mathcal{I}$ & $\mathcal{T}$ & $\mathcal{I}\mathcal{T}$ \\ \hline\hline
        AFM WC & 1 & -1 & -1 & 1 & 0 & 0 & -- & -- & $\checkmark$ \\ \hline
        AFM SHC & 0 & 1 & 0 & -1 & 1 & -1 & -- & -- & $\checkmark$ \\ \hline
        TRS WC & 0 & 0 & 0 & 0 & 0 & 0 &$\checkmark$ & $\checkmark$ & $\checkmark$ \\ \hline
        $\mathbb{Z}_{2}$C & -1 & -1 & 1 & 1 & 1 & -1 & $\checkmark$ & $\checkmark$ & $\checkmark$ \\ \hline
        \hline
    \end{tabular}
    \label{app_tab_hsp_state}
\end{table}

\newpage
Using the trial states defined in Eq.~\eqref{app_eq_trialwfs}, the expectation value at each HSP is given by
\begin{align}\label{app_eq_rho_gamma}
    \rho_{\bm{\gamma},\bm{g}}^{\sigma} = \left\{
\begin{array}{ll}
1 & \text{for}~\bm{g} = \bm{0}\\
0 & \text{otherwise}
\end{array}
\right.
\end{align}
and
\begin{align}\label{app_eq_rho_kappa}
3\rho_{\bm{\kappa_{j}},\bm{g}}^{\sigma} = \left\{
\begin{array}{ll}
1 & \text{for}~\bm{g} = \bm{0}\\
\Lambda_{\bm{\kappa}_{j},\bm{\kappa}_{j+1}}^{\sigma}\omega^{-\nu_{\kappa}^{\sigma}} & \text{for}~\bm{g} = \bm{g}_{j}\\
\Lambda_{\bm{\kappa}_{j},\bm{\kappa}_{j-1}}^{\sigma}\omega^{+\nu_{\kappa}^{\sigma}} & \text{for}~\bm{g} = -\bm{g}_{j-1}\\
0 & \text{otherwise}
\end{array}
\right.,~~~~~~
3\rho_{\bm{\kappa'_{j}},\bm{g}}^{\sigma} = \left\{
\begin{array}{ll}
1 & \text{for}~\bm{g} = \bm{0}\\
\Lambda_{\bm{\kappa'}_{j},\bm{\kappa'}_{j+1}}^{\sigma}\omega^{-\nu_{\kappa'}^{\sigma}} & \text{for}~\bm{g} = -\bm{g}_{j}\\
\Lambda_{\bm{\kappa'}_{j},\bm{\kappa'}_{j-1}}^{\sigma}\omega^{+\nu_{\kappa'}^{\sigma}} & \text{for}~\bm{g} = \bm{g}_{j-1}\\
0 & \text{otherwise}
\end{array}
\right.
\end{align}

Following Refs.~\cite{crepel2025efficient,soejima2024anomalous}, the Coulomb energy in each spin sector, given by Eq.~\ref{app_eq_spin_coulomb},
can be written as the function of $C_{3}^{\sigma}=\nu_{\kappa}^{\sigma}+\nu_{\kappa'}^{\sigma}$, 
which, for the states considered in Table~\ref{app_tab_hsp_state}, is precisely the spin Chern number modulo 3. The result is
\begin{align}\label{app_eq_spinsector}
    r_{s}A_{s}E_{\sigma}^{\rm{C}}= \frac{4}{3}v(\bm{g_{1}})\mathrm{Re}\left[\left(\Lambda_{\bm{\kappa}_{2},\bm{\kappa}_{1}}^{\uparrow}\right)^{2}\omega^{C_{s}}\right] - \frac{4}{3}v(\bm{\kappa_{1}})\mathrm{Re}\left[\left(\Lambda_{\bm{\kappa}_{2},\bm{\kappa'}_{1}}^{\uparrow}\right)^{2}\omega^{C_{s}}\right],
\end{align}
where the first and second term correspond the Hartree and Fock terms, respectively.

We now turn to $E_{\uparrow\downarrow}$, the Coulomb energy between opposite spins.
Summing the terms in Eq.~\ref{app_eq_spin_mix},
\begin{align}
    r_{s}A_{s} E_{\uparrow\downarrow} &= r_{s}A_{s} \left(E^{\uparrow\downarrow}_{1} + E^{\uparrow\downarrow}_{2} \right),
\end{align}
where
\begin{align}
    E^{\uparrow\downarrow}_{1} &= \frac{2}{3}v(\bm{g_{1}}) \mathrm{Re}\left[\left(\Lambda_{\bm{\kappa}_{2},\bm{\kappa}_{1}}^{\uparrow}\right)^{2}\left(\omega^{\nu_{\kappa}^{\uparrow}-\nu_{\kappa}^{\downarrow}}+\omega^{\nu_{\kappa'}^{\uparrow}-\nu_{\kappa'}^{\downarrow}}\right)\right], \label{app_eq_mixtot1} \\
    E^{\uparrow\downarrow}_{2} &= \frac{2}{3}v(\bm{g_{1}}) \left|\Lambda_{\bm{\kappa}_{2},\bm{\kappa}_{1}}^{\uparrow}\right|^{2}\mathrm{Re}\left[\omega^{\nu_{\kappa}^{\uparrow}+\nu_{\kappa'}^{\downarrow}}+\omega^{\nu_{\kappa'}^{\uparrow}+\nu_{\kappa}^{\downarrow}}\right]. \label{app_eq_mixtot2}
\end{align}
In deriving these expressions, we have used the fact that $v(\bm{g}_i)$ is isotropic, omitted the $v(\bm{0})$ term, which is the same in each symmetry sector, and used the relations,
\begin{align}
\Lambda_{\bm{\kappa}_{2},\bm{\kappa}_{1}}^{\uparrow}=\Lambda_{\bm{\kappa}_{j+1},\bm{\kappa}_{j}}^{\uparrow} = \Lambda_{\bm{\kappa}_{j},\bm{\kappa}_{j+1}}^{\downarrow}=\left(\Lambda_{\bm{\kappa'}_{j},\bm{\kappa'}_{j+1}}^{\uparrow}\right)^{*} = \left( \Lambda_{\bm{\kappa'}_{j+1},\bm{\kappa'}_j}^\downarrow \right)^*,
\end{align}
which follow from $C_{3z}$, $\mathcal{I}$ and time reversal $\mathcal{T}$ symmetry, as well as $\Lambda^\sigma_{\bm{k},\bm{k}'} = \left( \Lambda^\sigma_{\bm{k}',\bm{k}}\right)^*$, which follows from the definition of the form factors, provided in the \textit{End Matter}.

\begin{figure}
    \centering
    \includegraphics[width=1.\textwidth]{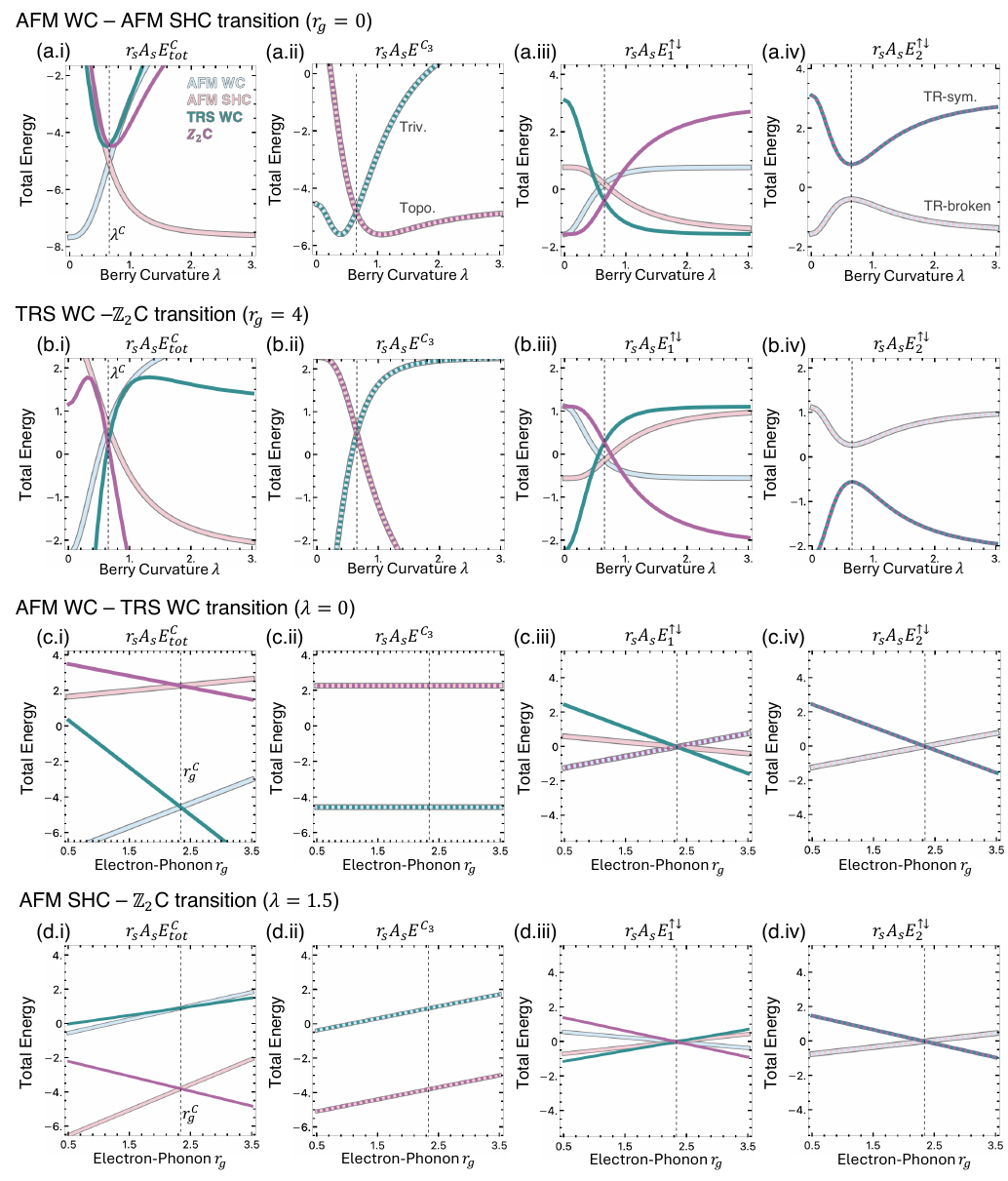}
    \caption{Phase transitions between different symmetry-broken states estimated from the perturbative approach described in SM~\ref{app_sec_hsp_model}. (a) AFM WC–AFM SHC transition at $r_g=0$. (b) TRS WC–$\mathbb{Z}_2$C transition at $r_g=4$. (c) AFM WC–TRS WC transition at $\lambda=0$. (d) AFM SHC–$\mathbb{Z}_2$C transition at $\lambda=1.5$. The four columns show the evolution of (i) the total Coulomb energy $E_C$; (ii) the sum of the Coulomb energies in the two spin sectors, $E^{C_3}=E^{C}{\uparrow}+E^{C}{\downarrow}$; (iii) the first contribution to the spin-mixing energy, $E^{\uparrow\downarrow}_{1}$; and (iv) the second contribution to the spin-mixing energy, $E^{\uparrow\downarrow}_{2}$, as functions of the Berry curvature concentration $\lambda$ [(a), (b)] or the electron–phonon coupling $r_g$ [(c), (d)]. The vertical dashed lines indicate the critical values of the corresponding tuning parameters at which the phase transitions occur. The colors indicate the different states, following the convention in Fig.~\ref{fig:phononphasediagram}, while dashed curves indicate energy branches that overlap with the corresponding solid curves. The spin-mixing contributions are defined in Eq.~\ref{app_eq_mixtot1} and \ref{app_eq_mixtot2}.}
    \label{app_hsp_total_e}
\end{figure}

Figure~\ref{app_hsp_total_e} shows the energies of competing states obtained from this perturbative approach: (i) the total Coulomb energy $E_{\mathrm{tot}}^{C}$ [Eq.~\ref{app_eq_total_coulomb}], and its decomposition into (ii) the sum of the spin-sector contributions $E^{C_3}=E_{\uparrow}^{C}+E_{\downarrow}^{C}$ and (iii, iv) the two opposite-spin Coulomb contributions defined in Eqs.~\ref{app_eq_mixtot1} and \ref{app_eq_mixtot2}, respectively. 
Since $E^{C_3}$ only depends on the spin Chern number, it distinguishes the topological states -- the AFM SHC and $\mathbb{Z}_2$C -- from the trivial states -- the AFM WC and the TRS WC -- but does not resolve within those pairs. On the other hand, using Table~\ref{app_tab_hsp_state}, the contribution $E_2^{\uparrow\downarrow}$ distinguishes the time-reversal-breaking states -- the AFM WC and AFM SHC -- from the time-reversal-symmetric states -- the TRS WC and $\mathbb{Z}_2$C -- but does not resolve within those pairs. $E_1^{\uparrow\downarrow}$ generically distinguishes between all four candidate states.

We first plot these energies for the bare Coulomb interaction:
Figure~\ref{app_hsp_total_e}(a) shows the topological transition from the AFM WC to the AFM SHC with increasing Berry-curvature concentration $\lambda$ in the absence of electron-phonon coupling ($r_g=0$). As shown in Fig.~\ref{app_hsp_total_e}(a.i), the lowest-energy state changes from the AFM WC (light blue) to the AFM SHC (pink) at $\lambda^{C,\nu=1}\simeq 0.64$. This transition originates from the crossing of the spin-sector energies [Fig.~\ref{app_hsp_total_e}(a.ii)], analogous to the WC-to-AHC transition in the spin-polarized system reported previously. The time-reversal-symmetry-breaking (AFM) and time-reversal-symmetric (TRS) states are degenerate in their spin-sector Coulomb energies, but this degeneracy is lifted by the opposite-spin Coulomb contributions [Figs.~\ref{app_hsp_total_e}(a.iii) and (a.iv)]. In particular, the second contribution, $E_{2}^{\uparrow\downarrow}$, favors the TRS-breaking states over the TRS states.

For electron-phonon coupling above a critical strength, the transition with increasing $\lambda$ instead occurs between the TRS WC and the $\mathbb{Z}_{2}$C, as shown in Fig.~\ref{app_hsp_total_e}(b). Although the transition occurs at the same critical value $\lambda^{C,\nu}$, the opposite-spin contribution $E{2}^{\uparrow\downarrow}$ now favors the TRS states [Fig.~\ref{app_hsp_total_e}(b.iv)].

To understand the transition between TRS-breaking and TRS-preserving states, Figs.~\ref{app_hsp_total_e}(c) and (d) show the energy dependence on the electron-phonon coupling $r_g$ for two different values of $\lambda$ above and below the topological transition. The transition to the TRS state occurs at $r_g^{C}\simeq 2.33$ [Figs.~\ref{app_hsp_total_e}(c.i) and (d.i)] for both values of $\lambda$.
We understand the $\lambda$-independence of the transition to the TRS state as follows: $E^{C_3}$ is independent of TRS and the energy differences between the TRS-preserving and -breaking states in $E_1^{\uparrow\downarrow}$ are small.
Thus, the transition is primarily driven by $E_{2}^{\uparrow\downarrow}$ [Figs.~\ref{app_hsp_total_e}(c.iv) and (d.iv)], whose expression is given in Eq.~\ref{app_eq_mixtot2}.
For the four states in Table~\ref{app_tab_hsp_state}, the sign of this term is given by the sign of $ v(\bm{g}_1)\mathrm{Re}[\omega^{\nu_{\kappa}^{\uparrow}+\nu_{\kappa'}^{\downarrow}}]$.
For TRS states, $\nu_{\kappa}^{\uparrow}+\nu_{\kappa'}^{\downarrow}=0$, giving $\mathrm{Re}[\omega^{\nu_{\kappa}^{\uparrow}+\nu_{\kappa'}^{\downarrow} }]=1$. In contrast, for TRS-breaking states, the corresponding sum is nonzero modulo three, yielding $\mathrm{Re}[\omega^{\nu_{\kappa}^{\uparrow}+\nu_{\kappa'}^{\downarrow} }]=-1/2$. Thus, the TRS states are energetically favored when $v(\bm{g}_{1})<0$, leading to the critical coupling $r_{g}^{C}=2\pi/|\bm{g}_{1}|\simeq 2.33$. The remaining degeneracy in $E_{2}^{\uparrow\downarrow}$ is lifted by the spin-sector contributions, as shown in Figs.~\ref{app_hsp_total_e}(c.ii) and (d.ii).

\section{Dependence on the short-range behavior of the Coulomb interaction}\label{app_sec_toy}

In the main text, we consider an effective interaction derived from the Holstein model, in which the phonon-mediated contribution introduces a singular contact term that suppresses the short-range Coulomb repulsion.
In this section, we show that such a singular contact term is not necessary to stabilize the TRS-preserving crystalline phases.
Specifically, we introduce a phenomenological interaction potential that remains positive at all distances while exhibiting suppressed short-range repulsion and show that this interaction also stabilizes TRS-preserving crystalline phases.

We consider a phenomenological interaction potential of the form
\begin{align}
    V_{toy}(\bm{r})&=\e^{-\alpha |\bm{r}|} - A~\e^{-\beta |\bm{r}|}, \nn \\
    v_{toy}(\bm{q})&=\frac{2\pi\alpha}{(|\bm{q}|^2+\alpha^2)^{3/2}} - A~\frac{2\pi\beta}{(|\bm{q}|^2+\beta^2)^{3/2}},
\end{align}
where the parameters $\alpha, \beta$, and $A$ are chosen such that $V_{toy}(\bm{r})>0$ for all $\bm{r}\in\mathbb{R}^2$, while the short-range repulsion is suppressed relative to the bare Coulomb interaction. Importantly, unlike the bare Coulomb interaction, $v_{toy}(\bm{q})$ is not strictly positive, which is necessary to realize the time-reversal-symmetric crystalline phases, as we show at the end of SM~\ref{app_sec_hsp_model}.

\begin{figure}
    \centering
    \includegraphics[width=0.7\textwidth]{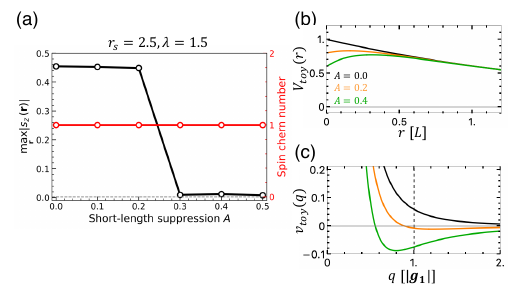}
    \caption{Toy model of repulsive interactions with short-range-suppression. (a) Maximum value of the real-space spin distribution (black) and spin Chern number (red) as functions of the magnitude $A$ , obtained from spin-conserving HF calculations. We set $r_s=2.5$ and $\lambda=1.5$. (b) Real-space profile of the short-range-suppressed toy Coulomb potential. (c) Momentum-space profile of the same potential; the smallest reciprocal lattice vector of the crystalline BZ is indicated by $\bm{g}_{1}$. Black, orange, and green curves in (b) and (c) correspond to $A=0$, $0.2$, and $0.4$, respectively. Comparing (a) and (c), the transition to vanishing real-space spin-polarization approximately coincides with the value of $A$ for which the Fourier component $v_{toy}(|\bm{g}_{1}|)$ goes negative, consistent with the criterion derived in SM~\ref{app_sec_hsp_model}.}
    \label{app_fig_toy}
\end{figure}

For simplicity, we fix $\alpha=0.5/L$ and $\beta=5/L$ and vary only $A$, where $L$ is the crystalline periodicity for the spin-unpolarized case.  The corresponding real-space interaction potentials are shown in Figs.~\ref{app_fig_toy}(b) and (c). Figure~\ref{app_fig_toy}(a) shows the results of spin-conserving self-consistent HF calculations at $r_s=2.5$ and $\lambda=1.5$ as a function of $A$. The maximum local spin polarization (black curve) exhibits a sharp drop to zero between $A=0.2$ and $A=0.3$, indicating a transition from the AFM SHC to the $\mathbb{Z}_2$ crystal, consistent with the behavior shown in Fig.~\ref{app_fig_spin_density}. We further find that the transition is consistent with the criterion $v(|\bm{g}_{1})<0$ derived from the perturbative model in SM~\ref{app_sec_hsp_model}, as shown in Fig.~\ref{app_fig_toy}(c).

These results suggest that the relative strength of short- and longer-range repulsive interactions plays an important role in determining the magnetic ordering of electronic crystals. This mechanism is reminiscent of the competition between spin-density-wave and charge-density-wave ordering in extended Hubbard models, where reducing the on-site repulsion relative to the nonlocal repulsion can favor charge ordering over antiferromagnetic ordering\cite{PhysRevB.39.9397,PhysRevB.48.7140}.

\newpage
\section{$\lambda$-jellium model with $k^4$ dispersion} \label{app_sec_n2_vs_n4}

In this section, we examine how the band dispersion affects the competition between spin-polarized and spin-unpolarized states. In the main text, we considered the conventional $\lambda$-jellium model with parabolic dispersion $k^2/r_s^2$. Here, we extend the HF calculations to a quartic dispersion by replacing the kinetic energy $k^2/r_s^2$ with $k^4/r_s^2$. We find that the shallower quartic dispersion can favor spin-unpolarized states over spin-polarized states.

To compare the $n=2$ and $n=4$ models, we introduce an effective dimensionless interaction parameter following Refs.~\cite{PhysRevB.103.125146,li2022tunable},
\begin{equation}
r_{s,\nu}^{\mathrm{eff}}
=\frac{U(a_\nu)}{E_{\mathrm{kin}}(k_{F,\nu})},
\end{equation}
where $E_{\mathrm{kin}}(k_{F,\nu})$ is the kinetic energy at the Fermi wave vector, measured from the band minimum, and $U(a_\nu)$ is the interaction energy at the characteristic length scale $a_\nu=\sqrt{\nu/(\pi\rho)}$. Here, $k_{F,\nu}=\sqrt{4\pi\rho/\nu}$, with $\nu=1$ and $2$ corresponding to spin-polarized and spin-unpolarized states, respectively. 
For the $\lambda$-jellium model,  $U(r)=(1/r_{s})/r$ and $E_{\mathrm{kin}}(k)=(1/r_{s}^2)k^n$ yields
\begin{equation}
r_{s,\nu}^{\mathrm{eff}}
=r_s 2^{-n}
\left(\frac{\pi\rho}{\nu}\right)^{(1-n)/2}.
\end{equation}

\begin{figure}
    \centering
    \includegraphics[width=.8\textwidth]{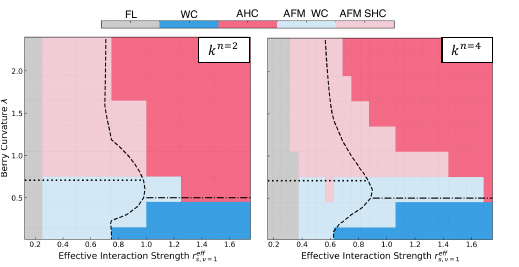}
    \caption{Phase diagrams of the spinful $\lambda$-jellium model obtained from spin-conserving HF calculations, as functions of $\lambda$ and the effective interaction parameter $r_{s,\nu=1}^{\mathrm{eff}}$. The left and right panels correspond to a $k^2$ ($n=2$) and $k^4$ ($n=4$) dispersion, respectively. The left panel reproduces the region $r_s\in[0,7]$ of Fig.~\ref{fig:phasediagram}(a), with the horizontal axis rescaled to $r_{s,\nu=1}^{\mathrm{eff}}$. The plotting conventions (colors and lines) follow Fig.~\ref{fig:phasediagram}.}
    \label{app_fig_compare_n2_n4}
\end{figure}

Figure~\ref{app_fig_compare_n2_n4} compares the phase diagrams for $n=2$ (left) and $n=4$ (right), with the effective interaction parameter  $r_{s,\nu=1}^{\mathrm{eff}}$ on the horizontal axis. The $n=2$ phase diagram corresponds to the region $r_s\in[0,7]$ of Fig.~\ref{fig:phasediagram}(a). At $\lambda=0.6$, the spin-unpolarized states persist up to approximately $r_{s,\nu=1}^{\mathrm{eff}}=1.6$ for $n=4$, compared with $r_{s,\nu=1}^{\mathrm{eff}}=1.2$ for $n=2$. We note that this comparison depends on the choice of reference scale: using $r_{s,\nu=2}^{\mathrm{eff}}$ instead, the critical values for $n=4$ are larger than those for $n=2$ over the entire range of $\lambda$ considered.

It makes sense that the shallower $k^4$ dispersion would help stabilize the spin-unpolarized states, since
at fixed electron density, spin-polarized states occupy a larger region of momentum space than spin-unpolarized states, leading to a greater kinetic-energy penalty for the steeper high-momentum dispersion. This effect becomes more pronounced for $k^4$ than for $k^2$, favoring spin-unpolarized crystalline states.

\end{document}